\documentclass[12pt]{article}
\usepackage{amssymb}
\usepackage{graphicx}
\usepackage{xcolor}

\definecolor{primary}{RGB}{0, 139, 139}      % Deep Ocean Blue
\definecolor{secondary}{RGB}{180, 40, 40}   % Crimson Red
\definecolor{accent}{RGB}{40, 120, 120}      % Elegant Teal
\usepackage[colorlinks=true]{hyperref}
\hypersetup{linkcolor=primary,citecolor=accent,urlcolor=secondary}

\begin{document}
\newcommand{\beq}{\begin{equation}}
\newcommand{\eeq}{\end{equation}}
\newcommand{\beqa}{\begin{eqnarray}}
\newcommand{\eeqa}{\end{eqnarray}}
\newcommand{\beqar}{\begin{eqnarray*}}
\newcommand{\eeqar}{\end{eqnarray*}}
\newcommand{\al}{\alpha}
\newcommand{\be}{\beta}
\newcommand{\del}{\delta}
\newcommand{\D}{\Delta}
\newcommand{\eps}{\epsilon}
\newcommand{\ga}{\gamma}
\newcommand{\Ga}{\Gamma}
\newcommand{\ka}{\kappa}
\newcommand{\nn}{\nonumber}
\newcommand{\inn}{\!\cdot\!}
\newcommand{\h}{\eta}
\newcommand{\ii}{\iota}
\newcommand{\kk}{\varphi}
\newcommand\F{{}_3F_2}
\newcommand{\la}{\lambda}
\newcommand{\La}{\Lambda}
\newcommand{\na}{\prt}
\newcommand{\Om}{\Omega}
\newcommand{\om}{\omega}
\newcommand{\p}{\Phi}
\newcommand{\sig}{\sigma}
\renewcommand{\t}{\theta}
\newcommand{\z}{\zeta}
\newcommand{\ssc}{\scriptscriptstyle}
\newcommand{\eg}{{\it e.g.,}\ }
\newcommand{\ie}{{\it i.e.,}\ }
\newcommand{\labell}[1]{\label{#1}} %{\label{#1}} %
\newcommand{\reef}[1]{(\ref{#1})}
\newcommand\prt{\partial}
\newcommand\veps{\varepsilon}
\newcommand{\pol}{\varepsilon}
\newcommand\vp{\varphi}
\newcommand\ls{\ell_s}
\newcommand\cF{{\cal F}}
\newcommand\cA{{\cal A}}
\newcommand\cS{{\cal S}}
\newcommand\cT{{\cal T}}
\newcommand\cV{{\cal V}}
\newcommand\cL{{\cal L}}
\newcommand\cM{{\cal M}}
\newcommand\cN{{\cal N}}
\newcommand\cG{{\cal G}}
\newcommand\cK{{\cal K}}
\newcommand\cH{{\cal H}}
\newcommand\cI{{\cal I}}
\newcommand\cJ{{\cal J}}
\newcommand\cl{{\iota}}
\newcommand\cP{{\cal P}}
\newcommand\cQ{{\cal Q}}
\newcommand\cg{{\tilde {{\cal G}}}}
\newcommand\cR{{\cal R}}
\newcommand\cB{{\cal B}}
\newcommand\cO{{\cal O}}
\newcommand\tcO{{\tilde {{\cal O}}}}
\newcommand\bz{\bar{z}}
\newcommand\bb{\bar{b}}
\newcommand\ba{\bar{a}}
\newcommand\bg{\bar{g}}
\newcommand\bc{\bar{c}}
\newcommand\bw{\bar{w}}
\newcommand\bX{\bar{X}}
\newcommand\bK{\bar{K}}
\newcommand\bA{\bar{A}}
\newcommand\bH{\bar{H}}
\newcommand\bF{\bar{F}}
\newcommand\bxi{\bar{\xi}}
\newcommand\bphi{\bar{\phi}}
\newcommand\bpsi{\bar{\psi}}
\newcommand\bprt{\bar{\prt}}
\newcommand\bet{\bar{\eta}}
\newcommand\btau{\bar{\tau}}
\newcommand\hF{\hat{F}}
\newcommand\hA{\hat{A}}
\newcommand\hT{\hat{T}}
\newcommand\htau{\hat{\tau}}
\newcommand\hD{\hat{D}}
\newcommand\hf{\hat{f}}
\newcommand\hK{\hat{K}}
\newcommand\hg{\hat{g}}
\newcommand\hp{\hat{\Phi}}
\newcommand\hi{\hat{i}}
\newcommand\ha{\hat{a}}
\newcommand\hb{\hat{b}}
\newcommand\hQ{\hat{Q}}
\newcommand\hP{\hat{\Phi}}
\newcommand\hS{\hat{S}}
\newcommand\hX{\hat{X}}
\newcommand\tL{\tilde{\cal L}}
\newcommand\hL{\hat{\cal L}}
\newcommand\tG{{\tilde G}}
\newcommand\tg{{\tilde g}}
\newcommand\tphi{{\widetilde \Phi}}
\newcommand\tPhi{{\widetilde \Phi}}
\newcommand\te{{\tilde e}}
\newcommand\tk{{\tilde k}}
\newcommand\tf{{\tilde f}}
\newcommand\tH{{\tilde H}}
\newcommand\ta{{\tilde a}}
\newcommand\tb{{\tilde b}}
\newcommand\tc{{\tilde c}}
\newcommand\td{{\tilde d}}
\newcommand\tm{{\tilde m}}
\newcommand\tmu{{\tilde \mu}}
\newcommand\tnu{{\tilde \nu}}
\newcommand\talpha{{\tilde \alpha}}
\newcommand\tbeta{{\tilde \beta}}
\newcommand\trho{{\tilde \rho}}
 \newcommand\tR{{\tilde R}}
\newcommand\teta{{\tilde \eta}}
\newcommand\tF{{\widetilde F}}
\newcommand\tK{{\tilde K}}
\newcommand\tE{{\widetilde E}}
\newcommand\tpsi{{\tilde \psi}}
\newcommand\tX{{\widetilde X}}
\newcommand\tD{{\widetilde D}}
\newcommand\tO{{\widetilde O}}
\newcommand\tS{{\tilde S}}
\newcommand\tB{{\tilde B}}
\newcommand\tA{{\widetilde A}}
\newcommand\tT{{\widetilde T}}
\newcommand\tC{{\widetilde C}}
\newcommand\tV{{\widetilde V}}
\newcommand\thF{{\widetilde {\hat {F}}}}
\newcommand\Tr{{\rm Tr}}
\newcommand\tr{{\rm tr}}
\newcommand\STr{{\rm STr}}
\newcommand\hR{\hat{R}}
\newcommand\M[2]{M^{#1}{}_{#2}}
\newcommand\MZ{\mathbb{Z}}
\newcommand\MR{\mathbb{R}}
\newcommand\bS{\textbf{ S}}
\newcommand\bI{\textbf{ I}}
\newcommand\bJ{\textbf{ J}}

%\begin{document}
\begin{titlepage}
\begin{center}

\vskip 0.5 cm
{\LARGE \bf 
The $\alpha'$-expansion of  tachyonic \\  \vskip 0.25 cm  S-matrix elements  
} 
\vskip 1.25 cm
 Mohammad R. Garousi \footnote{garousi@um.ac.ir}

\vskip 1 cm
{{\it Department of Physics, Faculty of Science, Ferdowsi University of Mashhad\\}{\it P.O. Box 1436, Mashhad, Iran}\\}
\vskip .1 cm
 \end{center}

\begin{abstract}

In this paper, we derive the \(\alpha'\)-expansions of S-matrix elements involving tachyon and massless vertex operators. By exploiting the mass-shell conditions for the external tachyon states, we show that the \(SL(2,\mathbb{R})\) symmetry of disk-level amplitudes uniquely fixes their representation in terms of the Mandelstam variables \(-\alpha'(k_i+k_j)^2\) and \(-2\alpha' k_i\cdot k_j\). Similarly, the \(SL(2,\mathbb{C})\) symmetry of sphere-level amplitudes uniquely fixes their representation in terms of the Mandelstam variables \(-\alpha'(p_i+p_j)^2/4\) and \(-\alpha' p_i\cdot p_j/2\). Consequently, the corresponding \(\alpha'\)-expansions are uniquely determined. These expansions are fully consistent with the covariant tachyon effective actions available in the literature. Furthermore, our results provide additional support for our earlier proposal that the \(\alpha'\)-expansion of string S-matrix elements excludes contributions involving an odd number of closed-string tachyons from the covariant spacetime effective action and an odd number of open-string tachyons from the covariant D-brane effective action in bosonic string theory.

\end{abstract}

%Keywords: T-duality, D-brane effective action
\end{titlepage}

\tableofcontents

\section{Introduction}

The lowest mode of a relativistic classical string propagating in flat spacetime is massless, but it becomes tachyonic upon quantization \cite{Polchinski:1998rq,Becker:2007zj}. Tachyons appear in various contexts in string theory. In particular, closed-string tachyons occur in the spectra of bosonic string theory \cite{Polchinski:1998rq,Becker:2007zj}, type 0 string theory \cite{Bergman:1999km,Klebanov:1998yya}, and non-supersymmetric heterotic string theories \cite{Dixon:1986iz,Alvarez-Gaume:1986ghj,Font:2002pq}. Open-string tachyons, on the other hand, appear in the spectra of D-branes in bosonic string theory and non-BPS D-branes in type II superstring theory. The presence of tachyons in these spectra signals the instability of flat spacetime or of the corresponding unstable D-brane configurations \cite{Polchinski:1998rq,Becker:2007zj}.

These instabilities can be investigated using either string field theory  \cite{Sen:1999mh,Sen:1999nx,Schnabl:2005gv,Berkovits:2000hf} or the  effective action approach \cite{Sen:1999md,Garousi:2000tr,Bergshoeff:2000dq,Kluson:2000iy,Tseytlin:2000mt,Gerasimov:2000zp,Kutasov:2003er,Garousi:2007fn}. In the latter approach, one may determine the covariant effective action by computing tachyonic S-matrix elements within the well-established world-sheet conformal field theory framework and examining their low-energy behavior \cite{Gross:1986iv,Gross:1986mw}. The low-energy expansion, or equivalently the \(\alpha'\)-expansion, of these amplitudes should be reproduced by the corresponding covariant effective action. In principle, matching the \(\alpha'\)-expansion of string amplitudes to that of the effective field theory amplitudes provides a systematic way to determine the appropriate covariant effective action \cite{Gross:1986iv,Gross:1986mw}.

The S-matrix elements are computed from world-sheet correlation functions of tachyon and massless vertex operators, which involve integrations over the positions of the vertex operators on the world-sheet. Disk-level and sphere-level string scattering amplitudes possess global conformal symmetries associated with the $SL(2,\mathbb{R})$ and $SL(2,\mathbb{C})$ transformations, respectively. These symmetries play a fundamental role in the construction and evaluation of string scattering amplitudes \cite{Veneziano:1968yb,Koba:1969kh,Virasoro:1969me,Shapiro:1969km,Polchinski:1998rq}.
In the standard procedure for deriving the $\alpha'$-expansions of S-matrix elements involving massless vertex operators, the positions of three vertex operators are first fixed at arbitrary points on the world-sheet to gauge-fix the $SL(2,\mathbb{R})$ or $SL(2,\mathbb{C})$ symmetry and obtain well-defined amplitudes. The resulting amplitudes are then evaluated explicitly in terms of Mandelstam variables and expanded in powers of the momenta of the external massless states, or equivalently, in powers of the Mandelstam variables. This procedure yields the $\alpha'$-expansion, which corresponds to the low-energy limit $\alpha'\rightarrow 0$ \cite{Gross:1986iv,Gross:1986mw}.

For S-matrix elements involving tachyon vertex operators, however, following the same procedure leads to an ambiguity in determining the $\alpha'$-expansion. This ambiguity arises because the momenta of the tachyon vertex operators satisfy the mass-shell condition $p^2+m^2=0$, and different ways of implementing this relation can lead to different momentum expansions \cite{Klebanov:1998yya}.

In this paper, we show that requiring the $\alpha'$-expansion of the S-matrix elements to be consistent with the $SL(2,\mathbb{R})$ or $SL(2,\mathbb{C})$ symmetry before gauge fixing uniquely determines how the tachyon mass-shell conditions must be implemented. This requirement leads to the introduction of two sets of Mandelstam variables, which we refer to as the old and new Mandelstam variables. After imposing the tachyon mass-shell conditions in this unique manner, the amplitudes can be expressed in terms of these two sets of Mandelstam variables, and the corresponding world-sheet symmetry can then be gauge-fixed by fixing the positions of three vertex operators. The resulting procedure yields an unambiguous $\alpha'$-expansion of the S-matrix elements in powers of the old and new Mandelstam variables. These expansions, in turn, should determine the corresponding covariant higher-derivative effective actions.

We will further demonstrate that the resulting $\alpha'$-expansion excludes contributions involving an odd number of closed-string tachyons from the covariant spacetime effective action and an odd number of open-string tachyons from the covariant D-brane effective action. This conclusion is consistent with the observation reported in \cite{Garousi:2026nvz}.

We have employed the tachyon on-shell conditions in a unique and consistent manner to obtain an unambiguous $\alpha'$-expansion on the string theory side. Similarly, the corresponding ambiguity on the effective field theory side must be resolved by adopting a consistent prescription for implementing the mass-shell condition. This ambiguity arises from the freedom to replace $\partial_\mu\partial^\mu T$ with $-T$ in the field theory description \cite{Tseytlin:1991bu,Banks:1991sg}.

On the effective field theory side, there is an additional freedom associated with field redefinitions \cite{Tseytlin:1986zz}. It has been shown in \cite{Garousi:2026imu} that, through an appropriate field redefinition of the tachyon, one can choose a scheme in which the undifferentiated closed-string tachyon appears in the spacetime effective action only through the tachyon potential, while all other couplings involve only covariant derivatives of the tachyon and the massless fields. Such a choice of field-redefinition scheme provides a consistent prescription for resolving the mass-shell ambiguity in the effective field theory.

Furthermore, within this scheme, T-duality invariance of the spacetime effective action requires that, at each order in $\alpha'$, the action be organized into two distinct sectors: a massless sector involving only massless fields and a tachyon sector involving both tachyonic and massless fields. T-duality constrains the coupling constants in both sectors, leaving only a finite number of undetermined parameters \cite{Garousi:2026sxb}. These remaining parameters can then be fixed by matching the effective field theory amplitudes to the corresponding $\alpha'$-expansions of the string S-matrix elements derived in this paper.

The effective action of D-branes in bosonic string theory and non-BPS D-branes in type II superstring theory are known to be described by tachyon DBI action \cite{Sen:1999md,Garousi:2000tr,Bergshoeff:2000dq,Kluson:2000iy}. This effective action has been shown to be consistent with S-matrix elements whose $\alpha'$-expansions were obtained using an ad hoc prescription \cite{Garousi:2002wq,Garousi:2003ur,Bitaghsir-Fadafan:2006iya,Garousi:2003pv}. We will show that the four-field couplings in this effective action are fully consistent with the leading terms in the $\alpha'$-expansions of the S-matrix elements derived in this paper. The systematic prescription for expanding the S-matrix elements developed here also provides an opportunity to compare the subleading terms in the expansions with the effective action. Such a comparison can be used to determine higher-derivative corrections to the tachyon DBI action, as well as six-field couplings, including the six-tachyon coupling in the open-string tachyon potential in the tachyon DBI action.

The organization of this paper is as follows. In Section 2, we study disk-level S-matrix elements. In Section 2.1, we show how the tachyon mass-shell conditions in the bosonic string theory can be used to rewrite an on-shell identity, which is required by $SL(2,\mathbb{R})$ invariance but is not compatible with the $\alpha'$-expansion, in a form that is consistent with both the $\alpha'$-expansion and $SL(2,\mathbb{R})$ symmetry. This is achieved by introducing two sets of Mandelstam variables, which we refer to as the old and new Mandelstam variables. In terms of these variables, the amplitude is manifestly invariant under $SL(2,\mathbb{R})$, and the on-shell identity is also compatible with the $\alpha'$-expansion.

In Subsection 2.1.1, we study the four-tachyon amplitude, derive its $\alpha'$-expansion, and demonstrate that the result is fully consistent with the tachyon DBI action. In Subsection 2.1.2, we show that the resulting $\alpha'$-expansion does not give rise to couplings involving an odd number of open-string tachyons. In Section 2.2, we consider amplitudes involving both tachyon and massless vertex operators and derive the corresponding old and new Mandelstam variables. In Section 2.3, we extend our analysis to disk-level amplitudes involving both open- and closed-string states and determine the appropriate Mandelstam variables. Finally, in Section 2.4, we consider non-BPS D-branes in type II superstring theory. In particular, Subsection 2.4.1 is devoted to the four-tachyon amplitude on non-BPS D-branes, for which we derive the $\alpha'$-expansion and demonstrate its consistency with the tachyon DBI action.

In Section 3, we study sphere-level S-matrix elements. In Section 3.1, we derive the old and new Mandelstam variables for amplitudes involving only closed-string tachyons. In Subsection 3.1.1, we examine the four-tachyon amplitude and show that its $\alpha'$-expansion agrees with the expansion considered in \cite{Garousi:2026imu,Garousi:2026sxb}, from which the quartic coupling in the closed-string tachyon potential in the bosonic string thoery was determined. We also examine the six-tachyon amplitude in Subsection 3.1.2. In Section 3.2, we derive the old and new Mandelstam variables for amplitudes involving both closed-string tachyon and massless vertex operators in the bosonic string theory. In Subsection 3.2.1, we examine the amplitude involving two tachyons and two gravitons and show that its $\alpha'$-expansion agrees with the result obtained in \cite{Garousi:2026imu,Garousi:2026sxb}. In Section 3.3, we study S-matrix elements in type 0 string theory and show that their $\alpha'$-expansion agrees with the expansion obtained in \cite{Garousi:2003db}.

Finally, in Section 4, we discuss our results and present our conclusions.

\section{ Disk-level S-matrix elements }

D-branes are non-perturbative excitations of string theory whose corresponding perturbative excitations are given by open string states \cite{Polchinski:1995mt}. D-branes can contract with themselves \cite{Bachas:1995kx} and also interact with closed string states, which are perturbative excitations of spacetime. The classical interactions among open string states, and between open and closed string states, are defined in perturbative string theory as disk-level correlation functions of the corresponding open string vertex operators on the boundary of the disk and closed string vertex operators in the interior of the disk. The conformal symmetry of the world-sheet theory allows us to map the disk world-sheet to the upper half-plane, in which the boundary of the disk is mapped to the real axis. The study of these amplitudes at low energy allows one to determine the world-volume effective action of D-branes \cite{Garousi:1996ad,Hashimoto:1996bf,Garousi:1998fg,Garousi:1999fu}. We are interested in the S-matrix elements that involve tachyon states as well as massless states. 
The \(\alpha'\)-expansion of these amplitudes determines the higher-derivative effective action of D-branes in terms of tachyon and massless fields. In the next section, we study the S-matrix element of only open string tachyons in bosonic string theory and its corresponding \(\alpha'\)-expansion.

\subsection{ S-matrix of  open string tachyons}

The disk-level S-matrix element of \(n\) open string tachyons is given by the following correlation function \cite{Polchinski:1998rq,Becker:2007zj}:
\beqa
A^{(n)}_{\rm disk}&\sim&\int _{-\infty}^\infty dx_1\cdots dx_n <V_1(k_1)\cdots V_n(k_n)>\,,
\eeqa
where the tachyon vertex operators are
\beqa
V_j(k_j)=:e^{2i k_j\cdot X(x_j)}:\,,\labell{tvertex}
\eeqa
with \(k_j^2=1/\alpha'\). %Our convention sets \(\alpha'=2\). 
The factor of \(2\) in the exponential results from the fact that the holomorphic field \(X^\mu(x)\) and the antiholomorphic field \(\bar{X}^\mu(x)\) on the real axis are taken to be the same. The integral of the vertex operators is over the entire real axis. However, the vertices cannot pass through each other, so one should split the integrals into a sum over the different non-cyclic orderings of the open string vertex operators.

The world-sheet propagator of the world-sheet fields \(X^{\mu}(x)\) is
\beqa
 \langle X^{\mu}(x) X^{\nu}(y) \rangle &=& -\frac{\alpha'}{2}\eta^{\mu\nu} \log(x-y)\,.\labell{pro}
 \eeqa
Using this propagator, one finds \cite{Polchinski:1998rq,Becker:2007zj}
\beqa
A^{(n)}_{\rm disk}&\sim&\int _{-\infty}^\infty dx_1\cdots dx_n\prod_{0<i<j\leq n}|x_{ij}|^{2\alpha'k_i\cdot k_j}\,,\labell{Amp1}
\eeqa
where \(x_{ij}=x_i-x_j\). We replace \(x_{ij}^{2\alpha' k_i\cdot k_j}\) by \(|x_{ij}|^{2\alpha' k_i\cdot k_j}\) to ensure that the amplitude is real. The integrand should be invariant under the global \(SL(2,\mathbb{R})\) transformation
\beqa
x&\rightarrow&\frac{ax+b}{cx+d}\,,
\eeqa
where the real constants satisfy \(ad-bc=1\). Under this transformation, one has
\beqa
dx_i&\rightarrow& \frac{dx_i}{(cx_i+d)^2}\,,\nn\\
x_{ij}&\rightarrow &\frac{x_{ij}}{(cx_i+d)(cx_j+d)}\,.\labell{SL2R}
\eeqa
Using the on-shell relation
\beqa
2\alpha'\sum_{j\neq i}k_i\cdot k_j&=&-2\,,\labell{on-shell}
\eeqa
for \(i=1,2,\ldots,n\), one finds that the integrand in \reef{Amp1} is invariant under the \(SL(2,\mathbb{R})\) transformation. To define the amplitude \reef{Amp1} properly, one should remove this symmetry by fixing three vertex operators at arbitrary points on the real axis.

The $\alpha'$-expansion of the amplitude \reef{Amp1} is expected to be reproduced by a higher-derivative expansion of the D-brane world-volume effective action involving only tachyon and massless fields. We therefore seek to derive the $\alpha'$-expansion of \reef{Amp1} in the limit $\alpha'\to 0$. However, the amplitude \reef{Amp1} is subject to the on-shell constraint \reef{on-shell}, which is not compatible with this limit as it stands. To overcome this difficulty, we use the on-shell relations to reformulate both the amplitude and the associated constraint in terms of appropriate kinematic variables, such that they are consistent with the $\alpha'\to 0$ expansion.

The amplitude \reef{Amp1} contains several physical channels in which tachyons, massless gauge bosons, and an infinite tower of massive string states can propagate. In contrast, the corresponding amplitude derived from the gauge-invariant effective action should contain only tachyon and massless states in its physical channels. Accordingly, its $\alpha'$-expansion should produce only tachyon and massless poles.
If all the vertex operators corresponded to massless states, the right-hand side of the constraint \reef{on-shell} would vanish. In this case, the $\alpha'$-expansion of the amplitude \reef{Amp1} would produce poles associated with the variables $-2\alpha' k_i\cdot k_j$, which can be rewritten as $-\alpha'(k_i+k_j)^2$. These poles correspond to the propagation of massless states in the corresponding field-theory amplitude. We refer to the variables $-\alpha'(k_i+k_j)^2$ as the old Mandelstam variables.
For tachyonic vertex operators, however, the variables $-2\alpha' k_i\cdot k_j$ can be rewritten as $-\alpha'(k_i+k_j)^2+2$. Consequently, an $\alpha'$-expansion in terms of these variables would generate poles corresponding to the propagation of a tachyonic state with twice the mass of the open-string tachyon. Such poles cannot arise from the corresponding field-theory amplitude. Furthermore, this expansion would not be consistent with the constraint \reef{on-shell} in the limit $\alpha'\to 0$.
To obtain an appropriate $\alpha'$-expansion, we move the constant term $-2$ on the right-hand side of the on-shell relation \reef{on-shell} to its left-hand side. We then express $only$ one of the factors $2\alpha' k_i\cdot k_j$ for each index $i$, appearing in both the amplitude \reef{Amp1} and the on-shell relation \reef{on-shell}, in terms of an old Mandelstam variable, while leaving all the remaining factors unchanged. We refer to these remaining variables as the new Mandelstam variables. With this choice of variables, the on-shell relation \reef{on-shell} becomes consistent with the limit $\alpha'\to 0$.

In fact, if we define the old Mandelstam variables \(S_{ij}\) and the new Mandelstam variables \(S'_{ij}\) as
\beqa
S_{ij}=-\alpha' (k_i+k_j)^2&;&S'_{ij}=-2\alpha' k_i\cdot k_j\,,\labell{oldnew}
\eeqa
where the two indices of \(S_{ij}\) should not be the same as the two indices of \(S'_{ij}\), then in terms of these variables the on-shell relation \reef{on-shell} becomes
\beqa
S_{ij}+\sum_{l\neq i,j}^n S'_{il}&=&0\,,\labell{on-shell1}
\eeqa
for \(i,j=1,2,\dots,n\). 
In the string-theory amplitude \reef{Amp1}, for each particle label \(i\), one should write one of the factors \(2\alpha' k_i\cdot k_j\) as \(2\alpha' k_i\cdot k_j=-2-S_{ij}\), and all others as \(2\alpha' k_i\cdot k_j=-S'_{ij}\). For example, for \(n=4\), one should write the amplitude as a sum of three amplitudes as follows:
\beqa
\prod_{0<i<j\leq 4}|x_{ij}|^{2\alpha'k_i\cdot k_j}&=&|x_{12}|^{-2-S_{12}}|x_{13}|^{-S'_{13}}|x_{14}|^{-S'_{14}}|x_{23}|^{-S'_{23}}|x_{24}|^{-S'_{24}}|x_{34}|^{-2-S_{34}}\,,\nn\\
\prod_{0<i<j\leq 4}|x_{ij}|^{2\alpha'k_i\cdot k_j}&=&|x_{12}|^{-S'_{12}}|x_{13}|^{-2-S_{13}}|x_{14}|^{-S'_{14}}|x_{23}|^{-S'_{23}}|x_{24}|^{-2-S_{24}}|x_{34}|^{-S'_{34}}\,,\nn\\
\prod_{0<i<j\leq 4}|x_{ij}|^{2\alpha'k_i\cdot k_j}&=&|x_{12}|^{-S'_{12}}|x_{13}|^{-S'_{13}}|x_{14}|^{-2-S_{14}}|x_{23}|^{-2-S_{23}}|x_{24}|^{-S'_{24}}|x_{34}|^{-S'_{34}}\,.
\eeqa
Note that in each case only one particle label has an old Mandelstam variable, and all others have new Mandelstam variables, as in the on-shell relation \reef{on-shell1}.

The string-theory amplitude \reef{Amp1} in terms of these variables can then have a unique \(\alpha'\)-expansion that sends \(S_{ij},S'_{ij}\to 0\), which is consistent with the on-shell relation \reef{on-shell1}. This expansion produces a series of terms at different orders of \(\alpha'\), which should correspond to an effective action. The effective action should be such that its corresponding S-matrix elements reproduce the above \(\alpha'\)-expansion of the string-theory S-matrix elements.

The \(S\)-channel poles are then massless poles, which should be present in the corresponding field theory amplitude. The \(S'\)-channel poles would be tachyonic poles. However, since the mass squared of this tachyon is twice the mass of the tachyon in bosonic string theory, this pole should not produce a tachyonic pole in field theory. In fact, it turns out that in this \(\alpha'\)-expansion, \(S'_{ij}\) does not appear as a pole at all. In other words, this \(\alpha'\)-expansion corresponds to a field theory that does not have couplings between three tachyons. In fact, we find that it is impossible to find an \(\alpha'\)-expansion that would be consistent with the on-shell relation \reef{on-shell} and produce a tachyon pole with the right tachyon mass. This is consistent with the observation that the gauge-invariant effective action cannot have an odd number of tachyons \cite{Garousi:2026nvz}. We will see later that if the S-matrix involves massless and tachyon vertex operators, then the corresponding \(\alpha'\)-expansion would have tachyon poles as well as massless poles.

The amplitude \reef{Amp1} can then be written in terms of the new and old Mandelstam variables as
\beqa
A^{(n)}_{\rm disk}&\sim&\int _{-\infty}^{\infty} dx_1\cdots dx_{n}\,\exp\Big[\sum_{0<i<j\leq n}\frac{\beta_i\beta_j}{|x_{ij}|^{2+S_{ij}}}\Big]\prod'_{0<i<j\leq n}|x_{ij}|^{-S'_{ij}}\,.\labell{Amp2}
\eeqa
In the exponential term, it is understood that one should expand it, pick out the terms multilinear in \(\beta_i\), and then set \(\beta_i\) to one. The prime on \(\prod'\) means excluding the \(x_{ij}\) terms that are produced by the exponential term. Using the on-shell relation \reef{on-shell1}, one can easily verify that the above amplitude is invariant under the \(SL(2,\mathbb{R})\) transformation. For even \(n\), the Mandelstam variables in the above amplitude satisfy the relation \reef{on-shell1}, so the amplitude has a clear \(\alpha'\)-expansion as \(\alpha'\to 0\). However, for odd \(n\), there is one particle index that does not appear in the exponential term. For that index, the sum of the new Mandelstam variables is \(-2\). Even though the amplitude is invariant under \(SL(2,\mathbb{R})\) transformations, it does not have an \(\alpha'\)-expansion. This is again consistent with the observation that the gauge invariant D-brane field theory of massless and tachyon fields in bosonic string theory has only couplings with an even number of open string tachyons \cite{Garousi:2026nvz}.

One should remove the \(SL(2,\mathbb{R})\) symmetry by fixing three vertex operators at arbitrary points on the real axis. For the \((123\cdots n)\)-ordering of the vertex operators, fixing \(x_1=0\), \(x_{n-1}=1\), and \(x_n=\infty\), the Faddeev–Popov determinant becomes \(J=x_n^2\), and the amplitude becomes well defined as
\beqa
A^{(n)}_{\rm disk}(12\cdots n)&=&\alpha\int _0^1 dx_2\cdots dx_{n-2}\,\exp\Big[\sum_{0<i<j\leq n-1}\frac{\beta_i\beta_j}{|x_{ij}|^{2+S_{ij}}}\Big]\prod'_{0<i<j\leq n-1}|x_{ij}|^{-S'_{ij}}\,,\labell{Amp21}
\eeqa
where \(\alpha\) is a normalization constant that can be fixed by comparing with field theory. For other orderings, one may fix the first vertex operator at 0, the last one at infinity, and the one before the last at 1. Then, similar to the above amplitude, the integral in the corresponding amplitude is over all other vertex operators. The total amplitude is the sum of all amplitudes for non-cyclic permutations of all tachyon vertex operators.

\subsubsection{Four tachyon amplitude}

To verify that the \(\alpha'\)-expansion of the amplitude \reef{Amp21} is consistent with the higher-derivative expansion of the world-volume effective action of the D-brane, we consider this amplitude for four tachyon states.

For \(n=4\), the amplitude \reef{Amp21} for the \((1234)\)-ordering is
 \beqa
 A^{(4)}_{\rm disk}(1234)&=&\alpha\int _0^1 dx_2\Big[|x_{12}|^{-2-S_{12}}|x_{13}|^{-S'_{13}}|x_{23}|^{-S'_{23}}\nn\\&&+|x_{12}|^{-S'_{12}}|x_{13}|^{-2-S_{13}}|x_{23}|^{-S'_{23}}+|x_{12}|^{-S'_{12}}|x_{13}|^{-S'_{13}}|x_{23}|^{-2-S_{23}}\Big]\,.
 \eeqa
In each term, the sum of the old and new Mandelstam variables is zero. That is,
\beqa
S_{12}+S'_{13}+S'_{23}&=&0\,,\nn\\
S'_{12}+S_{13}+S'_{23}&=&0\,,\nn\\
S'_{12}+S'_{13}+S_{23}&=&0\,.\labell{on-shell2}
\eeqa
Note that \(S'_{23}=S'_{14}\) and \(S_{23}=S_{14}\), so the above relations are the same as the on-shell relations in \reef{on-shell1}. Using \(|x_{13}|=1\) and the relation \(\int_0^1 dx\, x^\alpha(1-x)^\beta=\Gamma(1+\alpha)\Gamma(1+\beta)/\Gamma(2+\alpha+\beta)\), one can write the above amplitude as
\beqa
 A^{(4)}_{\rm disk}(1234)=\alpha\Big[\frac{\Gamma(-1-S_{12})\Gamma(1-S'_{23})}{\Gamma(-S_{12}-S'_{23})}+\frac{\Gamma(1-S'_{12})\Gamma(1-S'_{23})}{\Gamma(2-S'_{12}-S'_{23})}+\frac{\Gamma(1-S'_{12})\Gamma(-1-S_{23})}{\Gamma(-S'_{12}-S_{23})}\Big]\,.\nn
\eeqa
Note that for the \((1234)\)-ordering, there are only two physical channels. In the first term, they are the \(S_{12}\)-channel and the \(S'_{23}\)-channel. In the second term, they are the \(S'_{12}\)-channel and the \(S'_{23}\)-channel. In the last term, they are the \(S'_{12}\)-channel and the \(S_{23}\)-channel.

The amplitude for the \((1324)\)-ordering is
 \beqa
 A^{(4)}_{\rm disk}(1324)&=&\alpha\int _0^1 dx_3\Big[|x_{12}|^{-2-S_{12}}|x_{13}|^{-S'_{13}}|x_{23}|^{-S'_{23}}\nn\\&&+|x_{12}|^{-S'_{12}}|x_{13}|^{-2-S_{13}}|x_{23}|^{-S'_{23}}+|x_{12}|^{-S'_{12}}|x_{13}|^{-S'_{13}}|x_{23}|^{-2-S_{23}}\Big]\,.
 \eeqa
Using \(|x_{12}|=1\), one can write the above amplitude as
\beqa
 A^{(4)}_{\rm disk}(1324)=\alpha\Big[\frac{\Gamma(1-S'_{13})\Gamma(1-S'_{23})}{\Gamma(2-S'_{13}-S'_{23})}+\frac{\Gamma(-1-S_{13})\Gamma(1-S'_{23})}{\Gamma(-S_{13}-S'_{23})}+\frac{\Gamma(1-S'_{13})\Gamma(-1-S_{23})}{\Gamma(-S'_{13}-S_{23})}\Big]\,.\nn
\eeqa
The amplitude for the $(2134)$-ordering is
\beqa
 A^{(4)}_{\rm disk}(2134)=\alpha\Big[\frac{\Gamma(-1-S_{12})\Gamma(1-S'_{13})}{\Gamma(-S_{12}-S'_{13})}+\frac{\Gamma(1-S'_{12})\Gamma(-1-S_{13})}{\Gamma(-S'_{12}-S_{13})}+\frac{\Gamma(1-S'_{12})\Gamma(1-S'_{13})}{\Gamma(2-S'_{12}-S'_{13})}\Big]\,.\nn
\eeqa
The other orderings are the same as the above amplitudes. That is, \(A(2314)=A(1324)\), \(A(3124)=A(2134)\), and \(A(3214)=A(1234)\).

The $\alpha'$-expansion of each amplitude is obtained by taking the limit $\alpha'\to 0$. For the $(1234)$ ordering, this limit yields a massless pole in the $S_{12}$-channel from the first term, no massless pole from the second term, and a massless pole in the $S_{23}$-channel from the last term. Note that no tachyonic poles arise in this $\alpha'$-expansion, and the same is true for the expansions corresponding to the other orderings. Summing over all six orderings of the amplitude, namely, $(1234)+(1324)+(2134)+(2314)+(3124)+(3214)$, and using the on-shell relations \reef{on-shell2}, we obtain the following expansion:
\beqa
 A^{(4)}_{\rm disk}=-\alpha\pi^2\Big[S'_{13}S'_{12}+S'_{13}S'_{23}+S'_{12}S'_{23}\Big]+\cdots\,,\labell{4texpand}
\eeqa
 where the dots represent terms at three Mandelstam variables or \(\alpha'^3\)-terms and higher. The four-tachyon couplings in the corresponding D-brane effective action should reproduce the above expansion.

Now consider the tachyon DBI action \cite{Sen:1999md,Garousi:2000tr,Bergshoeff:2000dq,Kluson:2000iy}, which is believed to correctly describe the dynamics of unstable D\(_p\)-branes in slowly varying tachyon fields. It is given by
\beqa
S=-T_p\int d^{p+1}x V(\tau)\sqrt{-\det(\eta_{ab}+2\pi\alpha'\prt_a\tau\prt_b\tau)}\,,\labell{TDBI}
\eeqa
where the tachyon potential for bosonic string theory up to the quartic term is found to be \cite{Garousi:2003ai}
\beqa
V(\tau)=1-\pi\tau^2+\frac{\pi^2}{2}\tau^4+\cdots\,.\labell{v1}
\eeqa
Expanding the square root, one finds the following four-tachyon couplings:
\beqa
S^{\tau^4}=-T_p\pi^2\Big[\frac{1}{2}\tau^4-\alpha'\tau^2\prt_a\tau\prt^a\tau-\frac{\alpha'^2}{2}(\prt_a\tau\prt^a\tau)^2\Big]\,.
\eeqa
It produces the following amplitude in momentum space:
\beqa
A'^{(4)}=-iT_p\pi^2\Big[4-4\alpha'^2[(k_1\cdot k_3)^2+(k_1\cdot k_4)^2+(k_1\cdot k_2)^2]\Big]\,.
\eeqa
Since we have used on-shell relations to find the unique $\alpha'$-expansion in terms of old and new Mandelstam variables on the string theory side, we must also use on-shell relations to write the field theory amplitude in terms of these variables. In terms of the new Mandelstam variables, the above becomes
\beqa
A'^{(4)}=-2iT_p\pi^2\Big[S'_{13}S'_{12}+S'_{13}S'_{23}+S'_{12}S'_{23}\Big]\,,
\eeqa
which is the same as the corresponding terms in \reef{4texpand} after choosing the normalization constant to be \(\alpha=2iT_p\). The dots in \reef{4texpand} are expected to be related to higher-derivative corrections to the tachyon DBI action \reef{TDBI}, in which we are not interested in this paper.

\subsubsection{Absence of odd-tachyon couplings}

We have seen that the old and new Mandelstam variables in the \(n=4\) case dictate that the field theory at the limit \(\alpha'\to 0\) should not have couplings of three tachyons. In this subsection, we show that the corresponding Mandelstam variables for \(n=6,8,\cdots\) dictate that the field theory should not have couplings between an odd number of tachyons and one gauge boson; however, it does have couplings of an even number of tachyons and one gauge boson.

For \(n=6\), the amplitude \reef{Amp21} for the \((123456)\)-ordering is
 \beqa
 A^{(6)}_{\rm disk}(123456)&=&\alpha\int _0^1 dx_2dx_3dx_4\Big[|x_{12}|^{-2-S_{12}}|x_{13}|^{-S'_{13}}|x_{14}|^{-S'_{14}}|x_{15}|^{-S'_{15}}|x_{23}|^{-S'_{23}}|x_{24}|^{-S'_{24}}\nn\\&&\times|x_{25}|^{-S'_{25}}|x_{34}|^{-2-S_{34}}|x_{35}|^{-S'_{35}}|x_{45}|^{-S'_{45}}+\cdots\Big]=\sum_{n=1}^{15}A^{(6)}_n(123456)\,,
 \eeqa
where \(S_{12}, S_{34}\) are old Mandelstam variables and all others are new Mandelstam variables. In the above equation, the dots represent 14 other terms in which the two old Mandelstam variables have different permutations of the labels \(1,2,3,4,5\), i.e., \(S_{12}, S_{35}\) or \(S_{12}, S_{45}\), and so on. There are 15 Mandelstam variables in the \(n=6\) case. Using the fact that for the \((123456)\)-ordering, \(|x_{15}|=1\), one finds that there are 9 independent Mandelstam variables. The other 6 variables can be written in terms of the 9 variables. In the first term above, they are \(S_{12}, S'_{13}, S'_{14}, S'_{23}, S'_{24}, S'_{25}, S_{34}, S'_{35}, S'_{45}\). However, not all of them are physical channels that appear in the \((123456)\)-ordering in field theory. The physical channels correspond to joining two or three vertices to each other. They are  \((12)\)-, \((23)\)-, \((34)\)-, \((45)\)-, \((56)\)-, \((61)\)-, \((123)\)-, \((234)\)-, and \((345)\)-channels. Note that the \((456)\)-channel is the same as the \((123)\)-channel. The \((12)\)-channel, or \(S_{12}\)-channel, is a massless pole, which indicates that there is a nonzero coupling of two tachyons and one gauge boson, as well as a coupling of four tachyons and one gauge boson in the non-abelian tachyon action. The \((23)\)-channel, or \(S'_{23}\)-channel, has neither a massless nor a tachyon pole, so it contributes to the contact term of six-tachyon couplings in field theory. Similarly for the \((34)\)-, \((45)\)-, \((56)\)-, and \((61)\)-channels. Note that among the 15 Mandelstam variables in each term in the above amplitude, three of them are old Mandelstam variables, and all others are new Mandelstam variables. For example, in the first term above, \(S_{12}, S_{34}, S_{56}\) are old and all others are new Mandelstam variables.

To see if there are couplings of three tachyons and one gauge boson, one may consider the \((123)\)-channel in the first term of the above amplitude. The momentum in this channel is
\beqa
-\alpha'(k_1+k_2+k_3)^2+1&=&-\alpha'(k_1+k_2)^2-2\alpha' k_1\cdot k_3-2\alpha' k_2\cdot k_3\nn\\
&=&S_{12}+S'_{13}+S'_{23}\,.
\eeqa
The above relation indicates that, in the limit \(\alpha'\to 0\), the amplitude has a pole \(1/(S_{12}+S'_{13}+S'_{23})\) in the \((123)\)-channel, which is \(1/(-\alpha'(k_1+k_2+k_3)^2+1)\). Thus, the particle that propagates in this channel is the tachyon field. Hence, this channel indicates that there is a four-tachyon coupling in field theory. Similarly, for the \((234)\)-channel one finds
\beqa
-\alpha'(k_2+k_3+k_4)^2+1&=&-\alpha'(k_3+k_4)^2-2\alpha' k_2\cdot k_3-2\alpha' k_2\cdot k_4\nn\\
&=&S_{34}+S'_{23}+S'_{24}\,.
\eeqa
For the $(345)$-channel, one finds
\beqa
-\alpha'(k_3+k_4+k_5)^2+1&=&-\alpha'(k_3+k_4)^2-2\alpha' k_3\cdot k_5-2\alpha' k_4\cdot k_5\nn\\
&=&S_{34}+S'_{35}+S'_{45}\,.
\eeqa
Hence, there is no massless pole in these channels. Thus, the field theory has no couplings between three tachyons and one gauge boson. Instead, the pole is reproduced by the coupling of four tachyons.

For \(n=8\), the old Mandelstam variables in one term are \(S_{12}, S_{34}, S_{56}, S_{78}\), and all others are new Mandelstam variables. In the other terms, the old Mandelstam variables are permutations of the labels \(1,2,3,4,5,6,7,8\), and all remaining variables in each case are new Mandelstam variables. In this case, the physical channels for the \((12345678)\)-ordering include, among others, the \((1234)\)-channel. The momentum in this channel can be written as
\beqa
-\alpha'(k_1+k_2+k_3+k_4)^2&=&S_{12}+S_{34}+S'_{13}+S'_{14}+S'_{23}+S'_{24}\,,
\eeqa 
which indicates that a gauge boson propagates in this channel. Thus, there are no couplings between five tachyons, but there are nonzero couplings between four tachyons and one gauge boson. Similarly for \(n=10\) and higher. This is consistent with the observation that the gauge invariant field theory of D-branes in bosonic string theory has only an even number of open string tachyons \cite{Garousi:2026nvz}.

\subsection{ S-matrix of open string massless fields and tachyons}

The S-matrix element of \(m\) open string gauge bosons and \(n\) open string tachyons in bosonic string theory is given by the following correlation function \cite{Polchinski:1998rq,Becker:2007zj}:
\beqa
A^{(m+n)}_{\rm disk}\sim\int _{-\infty}^\infty dx_1\cdots dx_{m+n} <V_1(\z_{1},k_{1})\cdots V_m(\z_{m},k_{m})V_{m+1}(k_{m+1})\cdots V_{m+n}(k_{n+m})>\,,\labell{Amn}
\eeqa
where the tachyon vertex operator is given in \reef{tvertex} and the gauge boson vertex operator is given as 
\beqa
V_a(\z_a,k_a)&=&i:\z_a\cdot \prt X \,e^{2i k_a\cdot  X(x_a)}:\nn\\
&=&:e^{2i k_a\cdot X(x_a)+i\z_j\cdot \prt X(x_a)}:\,,
\eeqa
where \(\zeta_a\) is the gauge boson polarization vector, which satisfies \(k_a\cdot\zeta_a=0\) and \(k_a^2=0\). In the second line, it is understood that one should expand the exponential term involving the polarization vector and keep only the linear term in the polarization vector.

Using the propagator \reef{pro}, one finds \cite{Polchinski:1998rq,Becker:2007zj}
\beqa
A^{(m+n)}_{\rm disk}\sim\int _{-\infty}^\infty dx_1\cdots dx_{m+n}\prod_{0<i<j\leq m+n}|x_{ij}|^{2\alpha' k_i\cdot k_j}\exp\Big[\sum_{0<a<b\leq m}\frac{\z_a\cdot\z_b}{x_{ab}^2}-\sum_{i\neq a}\frac{2k_i\cdot\z_a}{x_{ia}}\Big]\,.\labell{Amp10}
\eeqa
Again, it is understood that one should expand the exponential term and keep only the linear term in each polarization vector. 

Using momentum conservation in the second term of the exponential, we can express one of the momenta, say, that of the last vertex operator, in terms of the remaining momenta. Then, by employing the on-shell 
condition \(k_a\cdot\zeta_a=0\), we can rewrite
\beqa
\sum_{i\neq a}\frac{2k_i\cdot\z_a}{x_{ia}}=\sum_{i\neq a,m+n}\frac{2k_i\cdot\z_a x_{(m+n)i}}{x_{ia}x_{(m+n)a}}\,.\labell{rul}
\eeqa
Hence, the transformation of both terms in the exponential term in \reef{Amp10} under the \(SL(2,\mathbb{R})\) transformation \reef{SL2R} produces the factor \((cx_a+d)^2(cx_b+d)^2\), which cancels with the transformation of \(dx_a dx_b\). Using the on-shell relations
\beqa
2\alpha'\sum_{j\neq i}^{m+n}k_i\cdot k_j&=&-2\,,\nn\\
2\alpha'\sum_{j\neq a}^{m+n}k_a\cdot k_j&=&0\,,\labell{on-shell4}
\eeqa
where \(m<i\leq m+n\) and \(0<a\leq m\), one observes that the integrand in \reef{Amp10} is invariant under the \(SL(2,\mathbb{R})\) transformation.

The second relation above is consistent with the \(\alpha'\)-expansion if one assigns \(2\alpha' k_a\cdot k_j\) to the new Mandelstam variables \(S'_{ai}\). That is,
\beqa
S'_{ai}&=&-2\alpha' k_a\cdot k_i\,,\labell{S'ai}
\eeqa
where \(a\) is a label for the gauge bosons and \(i\) is a label for the tachyons or gauge bosons. Then the first relation in \reef{on-shell4} indicates that, in order to be able to expand the amplitude at \(\alpha'\to 0\), one should change $only$ one of the variables \(2\alpha' k_i\cdot k_j\) for each \(m<i\leq m+n\) to an old Mandelstam variable, and take all other variables as new Mandelstam variables. That is,
\beqa
S_{ij}=-\alpha'(k_i+k_j)^2\,,\,S'_{lp}=-2\alpha' k_l\cdot k_p\,,\labell{Sij}
\eeqa
for $m<i,j\leq m+n$ ,  $0<p,l\leq m+n$ and $l\neq p\neq j$. The on-shell relations \reef{on-shell4}  then become
\beqa
S_{ij}+\sum_{l\neq i,j}^{m+n} S'_{il}&=&0\,,\nn\\
\sum_{l\neq a}^{m+n}S'_{al}&=&0\,,\labell{on-shell5}
\eeqa
where \(0<a\leq m\) and \(m<i,j\leq m+n\), which are consistent with the \(\alpha'\)-expansion. The \(S\)-channel and \(S'_{ab}\)-channel poles in the \(\alpha'\)-expansion may then be massless poles, which should be present in the corresponding field theory. The \(S'_{ia}\)-channel poles for \(m<i\leq m+n\) in the \(\alpha'\)-expansion may be tachyonic poles, in which the mass squared of this tachyon is the same as the mass of the tachyon in bosonic string theory. In fact, one can write \(S'_{ia}=-\alpha'(k_i+k_a)^2+1\), which corresponds to the propagation of the tachyon in this channel. However, the \(S'_{ij}\)-channel poles for \(m<i<j\leq m+n\) in the \(\alpha'\)-expansion are tachyonic poles in which the mass squared of this tachyon is twice the mass of the tachyon in bosonic string theory. Hence, the \(\alpha'\)-expansion should not produce such a tachyonic pole.

The amplitude \reef{Amp10} can then be written in terms of the new and old Mandelstam variables as
\beqa
A^{(n+m)}_{\rm disk}&\sim&\int _{-\infty}^{\infty} dx_1\cdots dx_{m+n}\,\exp\Big[\sum_{m<i<j\leq m+n}\frac{\beta_i\beta_j}{|x_{ij}|^{2+S_{ij}}}\Big]\prod'_{0<i<j\leq m+n}|x_{ij}|^{-S'_{ij}}\nn\\&&
\times \exp\Big[\sum_{0<a<b\leq m}\frac{\z_a\cdot\z_b}{x_{ab}^2}-\sum_{i\neq a,m+n}\frac{2k_i\cdot\z_a x_{(m+n)i}}{x_{ia}x_{(m+n)a}}\Big]\,.\labell{Amp20}
\eeqa
Using the on-shell relations \reef{on-shell5}, one finds that the integrand is invariant under the \(SL(2,\mathbb{R})\) transformation. Fixing this symmetry by fixing the position of the first state at 0, the last state at infinity, and the one before the last at 1, as in the pure tachyon amplitude, one can write the amplitude for specific orderings of the external states.

The amplitude for the \((123\cdots(m+n))\)-ordering is
\beqa
A^{(n+m)}_{\rm disk}(123\cdots (m+n))&\!\!\!\!\!=\!\!\!\!\!&\alpha\int _{0}^{1} dx_2\cdots dx_{m+n-2}\,\exp\Big[\sum_{m<i<j\leq m+n-1}\frac{\beta_i\beta_j}{|x_{ij}|^{2+S_{ij}}}\Big]\labell{Amp211}\\&&
\times\!\!\!\! \prod'_{0<i<j\leq m+n-1}|x_{ij}|^{-S'_{ij}}\exp\Big[\sum_{0<a<b\leq m}\frac{\z_a\cdot\z_b}{x_{ab}^2}-\sum_{i\neq a,m+n}\frac{2k_i\cdot\z_a x_{(m+n)i}}{x_{ia}x_{(m+n)a}}\Big]\,.\nn
\eeqa
The \(\alpha'\)-expansion of the above amplitude should be consistent with the tachyon DBI action \reef{TDBI} and its higher-derivative extension.

Tha above amplitude for one gauge boson and four tachyons becomes
 \beqa
 A^{(5)}_{\rm disk}(12345)&=&-\alpha\int _0^1 dx_2dx_3\Big[|x_{12}|^{-S'_{12}}|x_{13}|^{-S'_{13}}|x_{14}|^{-S'_{14}}|x_{23}|^{-2-S_{23}}|x_{24}|^{-S'_{24}}|x_{34}|^{-S'_{34}}\nn\\&&+|x_{12}|^{-S'_{12}}|x_{13}|^{-S'_{13}}|x_{14}|^{-S'_{14}}|x_{23}|^{-S'_{23}}|x_{24}|^{-2-S_{24}}|x_{34}|^{-S'_{34}}\nn\\&&+|x_{12}|^{-S'_{12}}|x_{13}|^{-S'_{13}}|x_{14}|^{-S'_{14}}|x_{23}|^{-S'_{23}}|x_{24}|^{-S'_{24}}|x_{34}|^{-2-S_{34}}\Big]\nn\\&&\times\left(\frac{2k_2\cdot\z_1x_{52}}{x_{21}x_{51}}+\frac{2k_3\cdot\z_1x_{53}}{x_{31}x_{51}}+\frac{2k_4\cdot\z_1x_{54}}{x_{41}x_{51}}\right)\,.
 \eeqa
Note that the first vertex operator is a gauge boson and the other operators are tachyons. In each term, the sum of the old and new Mandelstam variables is zero. That is,
\beqa
S'_{12}+S'_{13}+S'_{14}+S_{23}+S'_{24}+S'_{34}&=&0\,,\nn\\
S'_{12}+S'_{13}+S'_{14}+S'_{23}+S_{24}+S'_{34}&=&0\,,\nn\\
S'_{12}+S'_{13}+S'_{14}+S'_{23}+S'_{24}+S_{34}&=&0\,.\labell{on-shell22}
\eeqa
Since \(x_1=0\), \(x_4=1\), and \(x_5=\infty\), one has \(|x_{14}|=1\), so the amplitude becomes
\beqa
 A^{(5)}_{\rm disk}(12345)&=&-\alpha\int _0^1 dx_3\int_0^{x_3}dx_2\Big[x_2^{-S'_{12}}x_3^{-S'_{13}}(x_3-x_2)^{-2-S_{23}}(1-x_2)^{-S'_{24}}(1-x_3)^{-S'_{34}}\nn\\&&+x_2^{-S'_{12}}x_3^{-S'_{13}}(x_3-x_2)^{-S'_{23}}(1-x_2)^{-2-S_{24}}(1-x_3)^{-S'_{34}}\nn\\&&+x_2^{-S'_{12}}x_3^{-S'_{13}}(x_3-x_2)^{-S'_{23}}(1-x_2)^{-S'_{24}}(1-x_3)^{-2-S_{34}}\Big]\nn\\&&\times\left(\frac{2k_2\cdot\z_1}{x_2}+\frac{2k_3\cdot\z_1}{x_3}+2k_4\cdot\z_1\right)\,.\labell{Amp5}
 \eeqa
There are only five independent Mandelstam variables that appear in the above amplitude. The other five variables in each term can be written in terms of those that appear in the above amplitude.
The other variables in the first line are \(S'_{14}, S'_{15}, S'_{25}, S'_{35}, S_{45}\), which can be written in terms of the independent variables as
 \beqa
S'_{14}&=&-S_{23}-S'_{12}-S'_{13}-S'_{24}-S'_{34}\,,\nn\\
S'_{15}&=&S_{23}+S'_{24}+S'_{34}\,,\nn\\
S'_{25}&=&-S_{23}-S'_{12}-S'_{24}\,,\nn\\
S'_{35}&=&-S_{23}-S'_{13}-S'_{24}\,,\nn\\
S_{45}&=&S'_{12}+S'_{13}+S_{23}\,.
 \eeqa
 The other variables in the second line are \(S'_{14}, S'_{15}, S'_{25}, S_{35}, S'_{45}\), which can be written in terms of the independent variables as
 \beqa
S'_{14}&=&-S'_{23}-S'_{12}-S'_{13}-S_{24}-S'_{34}\,,\nn\\
S'_{15}&=&S'_{23}+S_{24}+S'_{34}\,,\nn\\
S'_{25}&=&-S'_{23}-S'_{12}-S_{24}\,,\nn\\
S_{35}&=&-S'_{23}-S'_{13}-S_{24}\,,\nn\\
S'_{45}&=&S'_{12}+S'_{13}+S'_{23}\,.
 \eeqa
And the other variables in the third line are \(S'_{14}, S'_{15}, S_{25}, S'_{35}, S'_{45}\), which can be written in terms of the independent variables as
 \beqa
S'_{14}&=&-S'_{23}-S'_{12}-S'_{13}-S'_{24}-S_{34}\,,\nn\\
S'_{15}&=&S'_{23}+S'_{24}+S_{34}\,,\nn\\
S_{25}&=&-S'_{23}-S'_{12}-S'_{24}\,,\nn\\
S'_{35}&=&-S'_{23}-S'_{13}-S'_{24}\,,\nn\\
S'_{45}&=&S'_{12}+S'_{13}+S'_{23}\,.
 \eeqa 
Note that there are two old Mandelstam variables and eight new Mandelstam variables in each case.

The five independent variables that appear in the amplitude \reef{Amp5} do not correspond to the physical channels in the field theory. The states that can be joined together on the boundary of the disk correspond to the physical channels in field theory.  It is obvious that for the \((12345)\)-ordering, the physical channels in the first term in \reef{Amp5} are the \(S'_{12}\)-, \(S_{23}\)-, \(S'_{34}\)-, \(S_{45}\)-, and \(S'_{15}\)-channels. There are tachyon poles in the \(S'_{12}\)- and \(S'_{15}\)-channels, and there are massless poles in the \(S_{23}\)- and \(S_{45}\)-channels. In the second term in \reef{Amp5}, they are the \(S'_{12}\)-, \(S'_{23}\)-, \(S'_{34}\)-, \(S'_{45}\)-, and \(S'_{15}\)-channels. There are tachyon poles in the \(S'_{12}\)- and \(S'_{15}\)-channels, and no massless poles in this case. In the last term in \reef{Amp5}, they are the \(S'_{12}\)-, \(S'_{23}\)-, \(S_{34}\)-, \(S'_{45}\)-, and \(S'_{15}\)-channels. There are tachyon poles in the \(S'_{12}\)- and \(S'_{15}\)-channels, and a massless pole in the \(S_{34}\)-channel. One may rewrite the amplitude \reef{Amp5} in terms of the physical variables and expand it at \(\alpha'\to 0\). Then one can compare the resulting leading-order terms with the non-abelian extension of the tachyon DBI action. Such a study has been done in \cite{Bitaghsir-Fadafan:2006iya} for non-BPS D-branes in superstring theory.\footnote{Note that the gauge boson in \cite{Bitaghsir-Fadafan:2006iya} is the last vertex operator, whereas here it is the first vertex operator. So to change the Mandelstam variables in \cite{Bitaghsir-Fadafan:2006iya} to those in the present paper, one should change the labels in \cite{Bitaghsir-Fadafan:2006iya} as \(5\to 1\), \(1\to 2\), \(2\to 3\), \(3\to 4\), \(4\to 5\). Then, if one uses on-shell relations to write the Mandelstam variables in \cite{Bitaghsir-Fadafan:2006iya} in terms of the new and old Mandelstam variables that we use in this paper, one finds that the expansion used in \cite{Bitaghsir-Fadafan:2006iya} is the same as the \(\alpha'\to 0\) expansion.}

\subsection{ S-matrix of  open and closed string states}

The disk-level S-matrix element of open and closed string states is similar to the amplitude \reef{Amn}, in which the vertex operators of closed string states are also added. The vertex operator of the closed string tachyon is given as
 \beqa
 V_i(p_i) &=& \int d^2z_i \, :e^{ip_i\cdot X(z_i)}:\,:e^{ip_i\cdot D\cdot X(\bar{z}_i)}:\,. \labell{Qtachyon}
 \eeqa
The tachyon momenta satisfy the on-shell relation \(p_i^2 = 4/\alpha'\). %Adopting the convention \(\alpha' = 2\), this reduces to \(p_i^2 = 2\). 
We employ the doubling trick \cite{Garousi:1996ad} to express the antiholomorphic part of the world-sheet field, \(\bar{X}^\mu\), in terms of the holomorphic field \(X^\mu\), which is implemented by the matrix \(D_{\mu}{}^{\nu} = \mathrm{diag}(\underbrace{1,1,\dots, 1}_{p+1}, -1,-1,\dots,-1)\). This matrix can be written as the subtraction of the world-volume unit matrix and the transverse-space unit matrix, i.e., \(D_{\mu}{}^{\nu}=V_{\mu}{}^{\nu}-N_{\mu}{}^{\nu}\). The world-sheet propagator is the same as \reef{pro}, in which \(x\) and \(y\) are replaced by the positions of the closed string, which can be anywhere in the entire complex plane. The vertex operator of the closed string graviton is given as
 \beqa
 V_a(p_a,\epsilon_a) &=& -(\epsilon_a \cdot D)_{\mu\nu} \int d^2z_a \, :\partial_{z_a} X^\mu(z_a) e^{ip_a\cdot X(z_a)}:\,:\partial_{\bar{z}_a} X^\nu(\bar{z}_a) e^{ip_a\cdot D\cdot X(\bar{z}_a)}:\,,
 \eeqa
with polarization \(\epsilon_a\) and the on-shell relations \(p_a^2 = 0\), \(p_a\cdot\epsilon_a=\epsilon_a\cdot p_a=0\). The polarization tensor is symmetric for the graviton, antisymmetric for the Kalb–Ramond field, and for the dilaton is given by
 \beqa
 \epsilon_a^{\mu\nu} &=& \frac{1}{\sqrt{D-2}} \left( \eta^{\mu\nu} - p_a^\mu \ell_a^\nu - p_a^\nu \ell_a^\mu \right)\,,
 \eeqa
where \(D\) is the dimension of spacetime, and the auxiliary vector \(\ell_a^\mu\) satisfies \(p_a \cdot \ell_a = 1\). Writing the polarization as \((\epsilon_a)_{\mu\nu}=(\zeta_a)_\mu(\bar{\zeta}_a)_\nu\), the vertex operator can be written as
  \beqa
 V_a(p_a,\epsilon_a) &=&  \int d^2z_a \, :e^{ip_a\cdot X(z_a)+i\z_a\cdot \partial_{z_a} X(z_a)}:\,:e^{ip_a\cdot D\cdot X(\bar{z}_a)+i\bar{\z}_a\cdot D\cdot \partial_{\bar{z}_a} X(\bar{z}_a)}:\,.\labell{Qgraviton}
 \eeqa
It is understood that one should expand the exponential term involving the polarization vectors and keep only the linear term in the polarization vectors.

The closed string tachyon vertex operator \reef{Qtachyon} is like two vertex operators of open string tachyon, one with momentum \(k_i=p_i/2\) and the other with momentum \(k_i=p_i\cdot D/2\). Similarly, the graviton vertex operator \reef{Qgraviton} is similar to two gauge boson vertex operators, one with momentum \(k_a=p_a/2\) and the same polarization vector, and the other with momentum \(k_a=p_a\cdot D/2\) and polarization vector \(\bar{\zeta}_a\cdot D\). So the amplitude of open and closed string states is given by \reef{Amp2} or \reef{Amp20}, in which some of the integrals corresponding to the closed string vertex operators are over the upper half complex plane, and the Mandelstam variables are given by \reef{S'ai} and \reef{Sij} with the above replacement for the labels of closed string momenta and for the corresponding labels of polarization vectors. At the end, one should replace the vectors corresponding to the closed string states as \(\zeta_a\bar{\zeta}_a=\epsilon_a\).

The old Mandelstam variables \(S_{ij}\) for the open string tachyon were defined such that, in the \(\alpha'\)-expansion, they produce massless poles in the corresponding field theory. For the closed string tachyon, however, the above replacement may not produce any physical channel in field theory. If so, one should not write that corresponding variable as an old Mandelstam variable. It should remain intact as a new Mandelstam variable. In fact, one can easily convince oneself that the physical poles generated by two external states in field theory produce either \(\alpha' p_i\cdot D\cdot p_i/2\), which is an open string pole, or \(\alpha' p_i\cdot p_j/2\), which is a closed string pole, or \(2\alpha' k_i\cdot k_j\), which is also an open string pole \cite{Garousi:1996ad}. There is neither a physical pole corresponding to \(\alpha' p_i\cdot D\cdot p_j/2\) for \(i\neq j\), nor a pole corresponding to \(\alpha' k_i\cdot V\cdot p_j\) in the field theory.

Hence, in the on-shell relations \reef{on-shell} corresponding to the case in which there are open and closed string states, one should not combine the \(-2\) on the right-hand side of \reef{on-shell} with \(\alpha'p_i\cdot D\cdot p_j/2\) to rewrite them as \(\alpha'(p_i+p_j\cdot D)^2/4\), because there is no pole in this channel in field theory. Moreover, the \(-2\) should not be combined with \(\alpha'k_i\cdot V\cdot p_j\), since there is no corresponding pole in the field-theory amplitude. In particular, such a combination does not yield \(\alpha'(k_i+V\cdot p_j/2)^2\), because \(p_j\cdot V\cdot p_j+p_j\cdot N\cdot p_j=4/\alpha'\). The \(-2\) should be combined with \(\alpha'p_i\cdot D\cdot p_i/2\) to rewrite them as \(\alpha'(p_i+p_i\cdot D)^2/4\), which is a massless pole in the open string channel. Note that $\eta+D=2V$. The \(-2\) can be combined with \(2\alpha'k_i\cdot k_j\) to rewrite them as \(\alpha'(k_i+k_j)^2\), which is also a massless pole in the open string channel, and the \(-2\) can also be combined with \(\alpha'p_i\cdot p_j/2\) to rewrite them as \(\alpha'(p_i+p_j)^2/4\), which is a massless pole in the closed string channel. The above replacement produces the amplitude which is invariant under the \(SL(2,\mathbb{R})\)-transformation. Fixing this symmetry, one may use the KLT-like relation \cite{Stieberger:2009hq}  to convert each remaining bulk integral to two boundary integrals. For the simple case of a two-closed-string amplitude \cite{Garousi:1996ad} or a one-closed-string and two-open-string amplitude \cite{Hashimoto:1996bf}, one can perform the remaining integral explicitly without transforming it to a boundary integral.

Using the above replacement in the amplitude \reef{Amp2}, one finds that the amplitude for two closed string tachyons becomes
\beqa
A^{(TT)}_{\rm disk}&=&\int d^2z_1 d^2z_2\Big[z_{1\bar{1}}^{-2-S_{1\bar{1}}}z_{12}^{-S'_{12}}z_{1\bar{2}}^{-S'_{1\bar{2}}}z_{\bar{1}2}^{-S'_{\bar{1}2}}z_{\bar{1}\bar{2}}^{-S'_{\bar{1}\bar{2}}}z_{2\bar{2}}^{-2-S_{2\bar{2}}}\nn\\&&
+z_{1\bar{1}}^{-S'_{1\bar{1}}}z_{12}^{-2-S_{12}}z_{1\bar{2}}^{-S'_{1\bar{2}}}z_{\bar{1}2}^{-S'_{\bar{1}2}}z_{\bar{1}\bar{2}}^{-2-S_{\bar{1}\bar{2}}}z_{2\bar{2}}^{-S'_{2\bar{2}}}\Big]\,,
\eeqa
where the old and new Mandelstam variables in the first line are
\beqa
S_{1\bar{1}}=S_{2\bar{2}}=-\frac{\alpha'}{4}(p_1+D\cdot p_1)^2\,,\,S'_{12}=S'_{\bar{1}\bar{2}}=-\frac{\alpha'}{2}p_1\cdot p_2\,,\,S'_{\bar{1}2}=S'_{1\bar{2}}=-\frac{\alpha'}{2}p_1\cdot D\cdot p_2\,,
\eeqa
and in the second line are
\beqa
S'_{1\bar{1}}=-\frac{\alpha'}{2}p_1\cdot D\cdot p_1\,,\, S'_{2\bar{2}}=-\frac{\alpha'}{2}p_2\cdot D\cdot p_2\,,\,S_{12}=S_{\bar{1}\bar{2}}=-\frac{\alpha'}{4}(p_1+ p_2)^2\,.
\eeqa
Fixing the \(SL(2,\mathbb{R})\) symmetry by setting \(z_1 = i\) and \(z_2 = iy\), which transforms the measure as \(\int d^2z_1\, d^2z_2 \rightarrow 4\int_0^1 (1-y^2)\,dy\), and then changing variables to \(y = \frac{1-\sqrt{x}}{1+\sqrt{x}}\) as in \cite{Garousi:1996ad}, one finds
 \beqa
 A^{(TT)} &=& \alpha \int_0^1 dx \,\Big[ x^{-S'_{12}} (1-x)^{-2-S_{2\bar{2}}}+x^{-2-S_{12}} (1-x)^{-S'_{2\bar{2}}}\Big]\,,
 \eeqa
where we have used the on-shell relation \(S_{1\bar{1}}+S'_{12}+S'_{1\bar{2}}=0\) in the first term and \(S'_{1\bar{1}}+S_{12}+S'_{1\bar{2}}=0\) and \(S'_{2\bar{2}}+S_{12}+S'_{1\bar{2}}=0\) in the second term. The above amplitude can be rewritten as
\beqa
 A^{(TT)}_{\rm disk} &=& \alpha \, \Big[B(1 - S'_{12}, \, -1 - S_{1\bar{1}})+B(-1 - S_{12}, \,  1- S'_{2\bar{2}})\Big]\,.
 \eeqa 
The \(\alpha'\)-expansion of this amplitude is then straightforward, with the following result:
\beqa
A^{(TT)}_{\rm disk}&=&\alpha\Big[-2-\frac{S'_{12}}{S_{1\bar{1}}}-\frac{S'_{2\bar{2}}}{S_{12}}+\cdots\Big]\,,
\eeqa
where the dots represent terms at order \(\alpha'\) and higher, which should be related to two-derivative and higher-order derivative couplings of two closed string tachyons to the D-brane. The field theory couplings corresponding to the above terms have been found in \cite{Garousi:2026nvz}.

To compare this expansion with the one in \cite{Garousi:2026nvz}, we set $\alpha'=2$ and define \(s=-p_1\cdot V\cdot p_1\) and \(t=-(p_1+p_2)^2\). Then the above expansion can be written as
 \beqa
A^{(TT)}_{\rm disk}&=&-2\alpha\Big[\frac{3}{4}-\frac{p_1\cdot N\cdot p_2}{4s}+\frac{2+2s}{t}+\cdots\Big]\,,
\eeqa
which is exactly the expansion that has been found in \cite{Garousi:2026nvz}. This expansion, in turn, is consistent with the field theory of the D-brane \reef{TDBI} if the tension of the D-brane is multiplied by the following tachyon function:
\beqa
f(T)=1+\frac{T}{4}+\frac{3}{32}T^2+\cdots\,,\labell{f}
\eeqa
where the dots represent \(T^3\) and higher orders, which should be found from the \(\alpha'\)-expansion of \(A^{(TTT)}\) and higher, in which we are not interested in this paper. The above function has been also found in \cite{Garousi:1999fu} for D-branes of type 0 theory.

Using the aforementioned replacement in the amplitude \reef{Amp2}, the amplitude for two open string and one closed string tachyons is
\beqa
A^{(\tau\tau T)}_{\rm disk}&=&\int dx_1dx_2 d^2z_3\Big[x_{12}^{-2-S_{12}}x_{13}^{-S'_{13}}x_{1\bar{3}}^{-S'_{1\bar{3}}}x_{23}^{-S'_{23}}x_{2\bar{3}}^{-S'_{2\bar{3}}}z_{3\bar{3}}^{-2-S_{3\bar{3}}}\Big]\,,
\eeqa
where the old and new Mandelstam variables are
\beqa
S_{12}=S_{3\bar{3}}=-\alpha'(k_1+k_2)^2\,,\,S'_{13}=S'_{1\bar{3}}=-\alpha' k_1\cdot p_3\,,\,S'_{23}=S'_{2\bar{3}}=-\alpha' k_2\cdot p_3\,.
\eeqa
They satisfy the on-shell relations
\beqa
S_{12}+S'_{13}+S'_{1\bar{3}}=0\,,\,S_{21}+S'_{23}+S'_{2\bar{3}}=0\,.
\eeqa
Using these relations, one finds there is only one independent variable, \(S_{12}\). So the amplitude can be written as
\beqa
A^{(\tau\tau T)}_{\rm disk}&=&\int dx_1dx_2 d^2z_3\Big[x_{12}^{-2-S_{12}}x_{13}^{-S_{12}/2}x_{1\bar{3}}^{-S_{12}/2}x_{23}^{-S_{12}/2}x_{2\bar{3}}^{-S_{12}/2}z_{3\bar{3}}^{-2-S_{12}}\Big]\,.
\eeqa
Fixing the \(SL(2,\mathbb{R})\) symmetry by fixing \(x_2=\infty\) and \(z_3=i\), one finds
\beqa
A^{(\tau\tau T)}_{\rm disk}&=&\alpha\int_{-\infty}^{\infty} dx_1\Big[(x_1-i)^{-S_{12}/2}(x_1+i)^{-S_{12}/2}(2)^{-2-S_{12}}\Big]\nn\\
&=&\pi\alpha\frac{\Gamma(-1-S_{12})}{\Big[\Gamma(-S_{12}/2)\Big]^2}
\,.\eeqa
Its \(\alpha'\)-expansion produces the following terms:
\beqa
A^{(\tau\tau T)}_{\rm disk}&=&\pi\alpha\Big[\frac{1}{4}S_{12}-\frac{1}{4}S_{12}^2+\cdots\Big]\,.
\eeqa
One can easily observe that the tachyon action \reef{TDBI}, in which the closed string tachyon function \reef{f} is inserted, produces couplings \(T(-\pi \tau^2+\pi\alpha'\partial_a\tau\partial^a\tau)\). In momentum space, it becomes \(\pi S_{12}\), which is consistent with the leading-order term of the above expansion. 

Hence, our prescription for writing the disk-level amplitudes in bosonic string theory in terms of old and new Mandelstam variables produces an \(\alpha'\)-expansion whose leading orders are fully consistent with the tachyon DBI action in bosonic string theory. In the next subsection, we show that a similar prescription exists for the disk-level amplitude in type II superstring theory, where the \(\alpha'\)-expansion is consistent with the tachyon DBI action of non-BPS D-branes in type II superstring theory.

\subsection{ S-matrix of  open superstring tachyons}

Type II superstring theory has BPS D-branes, which are stable, and non-BPS D-branes, which are unstable due to the fact that their perturbative spectrum contains an open string tachyon \cite{Becker:2007zj}. The S-matrix element of \(n\) such open superstring tachyons is given by \cite{Polchinski:1998rq,Becker:2007zj}
\beqa
A^{(n)}_{\rm disk}&\sim&\int _\infty^\infty dx_1\cdots dx_n <V_1^{0}(k_1)V_2^{0}(k_2)\cdots V_{n-2}^{0}(k_{n-2}) V_{n-1}^{-1}(k_{n-1}) V_{n}^{-1}(k_{n})>\,,
\eeqa
in which the tachyon vertex operators in the \(0\)-picture and the \((-1)\)-picture are
\beqa
V_j^0(k_j)&=&:2ik_j\cdot \psi e^{2i k_j\cdot X(x_j)}:\,,\labell{tvertex0}\\
V_j^{-1}(k_j)&=&:e^{-\phi} e^{2i k_j\cdot X(x_j)}:\,,\nn
\eeqa
where \(k_j^2=1/(2\alpha')\). The world-sheet propagator for the fields \(X^{\mu}(x)\) is given in \reef{pro}, and for the fields \(\psi^\mu(x)\) and the superghost field \(\phi(x)\) are
\beqa
 \langle \psi^{\mu}(x) \psi^{\nu}(y) \rangle &=& -\frac{\alpha'}{2}\frac{\eta^{\mu\nu}}{ x-y}\,,\labell{pro0}\\
  \langle \phi(x) \phi(y) \rangle &=& -\log(x-y)\,.\nn
 \eeqa
The background supercharge of the disk is \(-2\); hence, there are two vertex operators in the \((-1)\)-picture and all others in the \(0\)-picture. 

Using the propagators for the fields \(X^{\mu}\) and \(\phi\), one finds
\beqa
A^{(n)}_{\rm disk}\sim\int _{-\infty}^\infty dx_1\cdots dx_n\,x_{(n-1)n}^{-1}<:2ik_1\cdot \psi ::2ik_2\cdot \psi :\cdots :2ik_{n-2}\cdot \psi :> \prod_{0<i<j\leq n}|x_{ij}|^{2\alpha' k_i\cdot k_j}\,.\labell{Amp11}
\eeqa
 The correlation of the fields \(\psi^{\mu}\) produces different orderings of \(k_1\cdot k_2 x_{12}^{-1} k_3\cdot k_4 x_{34}^{-1} \cdots k_{n-3}\cdot k_{n-2} x_{(n-3)(n-2)}^{-1}\). Each particle label \(1,2,\cdots,n-2\) appears once in this correlation, and there is a different sign for each term because the world-sheet field \(\psi^\mu\) is a fermion. We call such a correlation function \(C_n(2\alpha' k_i\cdot k_j x_{ij}^{-1})\). For \(n=4\) and \(n=6\), this function is
\beqa
C_4&=&2\alpha'k_1\cdot k_2 x_{12}^{-1}\,,\\
 C_6&=&4\alpha'^2k_1\cdot k_2 k_3\cdot k_4 x_{12}^{-1}x_{34}^{-1}-4\alpha'^2k_1\cdot k_3 k_2\cdot k_4 x_{13}^{-1}x_{24}^{-1}+4\alpha'^2k_1\cdot k_4 k_2\cdot k_3 x_{14}^{-1}x_{23}^{-1}\,.\nn
\eeqa
Similarly for \(n=8\) and higher. Since there are factors \(x_{ij}^{-1}\) for all particle labels from the correlation of \(\phi\) and \(\psi^{\mu}\), one can easily observe that, using the following on-shell relation,
\beqa
2\alpha'\sum_{j\neq i}k_i\cdot k_j&=&-1\,,\labell{on-shells}
\eeqa
for \(i=1,2,\cdots,n\), one finds that the integrand in \reef{Amp11} is invariant under the \(SL(2,\mathbb{R})\) transformation.

If one defines the old and new Mandelstam variables as in \reef{oldnew}, then the above on-shell relations become the same as the corresponding on-shell relations \reef{on-shell1} in the bosonic case. In the string-theory amplitude \reef{Amp11}, for each particle label \(i\), one should write one of the factors \(2\alpha' k_i\cdot k_j\) as \(2\alpha' k_i\cdot k_j=-1-S_{ij}\), and all others as \(2\alpha' k_i\cdot k_j=-S'_{ij}\). The string theory amplitude \reef{Amp11} in terms of these variables can then have a unique \(\alpha'\)-expansion that sends \(S_{ij},S'_{ij}\) to zero, which is consistent with the on-shell relation \reef{on-shell1}. The amplitude \reef{Amp11} can then be written in terms of the new and old Mandelstam variables as
\beqa
A^{(n)}_{\rm disk}\sim\int _{-\infty}^{\infty} dx_1\cdots dx_{n}\,x_{(n-1)n}^{-1}\,\exp\Big[\sum_{0<i<j\leq n}\frac{\beta_i\beta_j}{|x_{ij}|^{S_{ij}}{x_{ij}}}\Big]\prod'_{0<i<j\leq n}|x_{ij}|^{-S'_{ij}}C_n(S_{ij}x_{ij}^{-1}, S'_{ij}x_{ij}^{-1}).\labell{Amp22}
\eeqa
In the exponential term, it is again understood that one should expand it, pick out the terms multilinear in \(\beta_i\), and then set \(\beta_i\) to one. The Mandelstam variables in \(C_n\) are those that appear in the expansion of the exponential term, and in $\prod'$.

Unlike the bosonic theory, in which the amplitude in terms of old Mandelstam variables produces \(x_{ij}^2\) in the denominator of the exponential term—so that the denominator can be written unambiguously in \reef{Amp2} as \(|x_{ij}|^{2+S_{ij}}\)—in the supersymmetric case there is an ambiguity in the sign of \(x_{ij}\) in the denominator of the exponential term. Thus, there is a sign ambiguity in writing the denominator as \(|x_{ij}|^{1+S_{ij}}\).

It is obvious that the above amplitude is invariant under the \(SL(2,\mathbb{R})\) transformations. For the \((123\cdots n)\)-ordering of the vertex operators, fixing \(x_1=0\), \(x_{n-1}=1\), and \(x_n=\infty\) to remove the \(SL(2,\mathbb{R})\) symmetry, the amplitude becomes
\beqa
A^{(n)}_{\rm disk}(12\cdots n)&=&\alpha\int _0^1 dx_2\cdots dx_{n-2}\,\exp\Big[\pm\sum_{0<i<j\leq n-1}\frac{\beta_i\beta_j}{|x_{ij}|^{1+S_{ij}}}\Big]\prod'_{0<i<j\leq n-1}|x_{ij}|^{-S'_{ij}}\nn\\&&\times C_n(S_{ij}x_{ij}^{-1}, S'_{ij}x_{ij}^{-1})\,.\labell{Amp212}
\eeqa
The sign of the exponential term is ambiguous, as clarified in the previous paragraph. We propose fixing this sign ambiguity for the \((12\cdots n)\)-ordering by choosing \(x_{ij}=|x_{ij}|\) if \(i=j-1,j-3,\cdots\), and \(x_{ij}=-|x_{ij}|\) if \(i=j-2,j-4,\cdots\). For a given ordering other than the \((12\cdots n)\)-ordering, we write the amplitude by replacing the poles of the amplitude in the \((12\cdots n)\)-ordering with the appropriate poles in the given ordering. The total amplitude is the sum of all amplitudes for non-cyclic permutations of all vertex operators.

Including a massless vertex operator in the above amplitude is similar to the bosonic case. In superstring theory, the on-shell relations are the same as in \reef{on-shell4}, in which \(-2\) should be replaced by \(-1\). The old and new Mandelstam variables are the same as \reef{Sij}, which satisfy the on-shell relations \reef{on-shell5}. The closed string tachyon vertex operator in type 0 theory can also be included in the disk-level amplitude as in the bosonic theory.

 \subsubsection{Four tachyon amplitude}

For \(n=4\), the amplitude \reef{Amp212} for the \((1234)\)-ordering is
 \beqa
 A^{(4)}_{\rm disk}(1234)&=&\alpha\int _0^1 dx_2\, x_{12}^{-1}\Big[(-1-S_{12})|x_{12}|^{-1-S_{12}}|x_{13}|^{-S'_{13}}|x_{23}|^{-S'_{23}}\nn\\&&+S'_{12}|x_{12}|^{-S'_{12}}|x_{13}|^{-1-S_{13}}|x_{23}|^{-S'_{23}}-S'_{12}|x_{12}|^{-S'_{12}}|x_{13}|^{-S'_{13}}|x_{23}|^{-1-S_{23}}\Big]\,,\nn
 \eeqa
where we have fixed the sign of the exponential terms in \reef{Amp212} using the prescription that fixed \(|x_{13}|^{-S_{13}}x_{13}^{-1}=-|x_{13}|^{-1-S_{13}}\), \(|x_{12}|^{-S_{12}}x_{12}^{-1}=|x_{12}|^{-1-S_{12}}\), and \(|x_{23}|^{-S_{23}}x_{23}^{-1}=|x_{23}|^{-1-S_{23}}\). In each term, the sum of the old and new Mandelstam variables is zero. Using \(|x_{13}|=1\) for the \((1234)\)-ordering, one can write the above amplitude as
\beqa
 A^{(4)}_{\rm disk}(1234)=-\alpha\Big[\frac{\Gamma(-S_{12})\Gamma(1-S'_{23})}{\Gamma(-S_{12}-S'_{23})}-\frac{\Gamma(1-S'_{12})\Gamma(1-S'_{23})}{\Gamma(1-S'_{12}-S'_{23})}+\frac{\Gamma(1-S'_{12})\Gamma(-S_{23})}{\Gamma(-S'_{12}-S_{23})}\Big]\,,\nn
\eeqa
where we have also used \(x\Gamma(x)=\Gamma(1+x)\). There is no tachyonic pole, as expected. Note that the signs of all three terms are not the same, in contrast to the corresponding amplitude in the bosonic theory in section 2.1.1, which results from the sign ambiguity in the amplitude \reef{Amp212} in the superstring amplitude.

The above amplitude has a massless pole in the \(S_{12}\)-channel and in the \(S_{23}\)-channel.
The amplitude for the \((1324)\)-ordering should be the same as the above amplitude but with massless poles in the \(S_{13}\)-channel and in the \(S_{23}\)-channel. It is
\beqa
 A^{(4)}_{\rm disk}(1324)=-\alpha\Big[-\frac{\Gamma(1-S'_{13})\Gamma(1-S'_{23})}{\Gamma(1-S'_{13}-S'_{23})}+\frac{\Gamma(-S_{13})\Gamma(1-S'_{23})}{\Gamma(-S_{13}-S'_{23})}+\frac{\Gamma(1-S'_{13})\Gamma(-S_{23})}{\Gamma(-S'_{13}-S_{23})}\Big]\,.\nn
\eeqa
The amplitude for the \((2134)\)-ordering should be the same as the above amplitude but with massless poles in the \(S_{12}\)-channel and in the \(S_{13}\)-channel. It is
\beqa
 A^{(4)}_{\rm disk}(2134)=-\alpha\Big[\frac{\Gamma(-S_{12})\Gamma(1-S'_{13})}{\Gamma(-S_{12}-S'_{13})}+\frac{\Gamma(1-S'_{12})\Gamma(-S_{13})}{\Gamma(-S'_{12}-S_{13})}-\frac{\Gamma(1-S'_{12})\Gamma(1-S'_{13})}{\Gamma(1-S'_{12}-S'_{13})}\Big]\,.\nn
\eeqa
The other orderings are the same as the above amplitudes. That is, \(A(2314)=A(1324)\), \(A(3124)=A(2134)\), and \(A(3214)=A(1234)\).

The \(\alpha'\)-expansion of each amplitude can be found by sending \(\alpha'\) to zero. Adding all orderings of the amplitudes, and using the on-shell relations \reef{on-shell2}, one finds the following expansion:
\beqa
 A^{(4)}_{\rm disk}=-\alpha\pi^2\Big[S'_{13}S'_{12}+S'_{13}S'_{23}+S'_{12}S'_{23}\Big]+\cdots\,,\labell{4texpands}
\eeqa
where the dots represent terms at three Mandelstam variables or \(\alpha'^3\)-terms and higher. The four-tachyon couplings in the corresponding D-brane effective action should reproduce the above expansion.

Now consider the tachyon DBI action \reef{TDBI} for non-BPS D\(_p\)-branes in superstring theory. The tachyon potential for superstring theory up to the quartic term is found to be \cite{Garousi:2003pv}
\beqa
V(\tau)=1-\frac{\pi}{2}\tau^2+\frac{\pi^2}{8}\tau^4+\cdots\,.\labell{v2}
\eeqa
Expanding the square root, one finds the following four-tachyon couplings:
\beqa
S^{\tau^4}=-T_p\pi^2\Big[\frac{1}{8}\tau^4-\frac{\alpha'}{2}\tau^2\prt_a\tau\prt^a\tau-\frac{\alpha'^2}{2}(\prt_a\tau\prt^a\tau)^2\Big]\,.
\eeqa
It produces the following amplitude in momentum space:
\beqa
A'^{(4)}=-iT_p\pi^2\Big[1-4\alpha'^2[(k_1\cdot k_3)^2+(k_1\cdot k_4)^2+(k_1\cdot k_2)^2]\Big]\,.
\eeqa
In terms of the new Mandelstam variables in superstring theory, it becomes
\beqa
A'^{(4)}=-2iT_p\pi^2\Big[S'_{13}S'_{12}+S'_{13}S'_{23}+S'_{12}S'_{23}\Big]\,,
\eeqa
which is the same as the corresponding terms in \reef{4texpand} after choosing the normalization constant to be \(\alpha=2iT_p\).

\section{ Sphere-level S-matrix elements }

The classical interactions of closed string states are defined in perturbative string theory as sphere-level correlations of the corresponding closed string vertex operators on the sphere. The conformal symmetry of the world-sheet theory allows us to map the sphere world-sheet to the entire complex plane \cite{Polchinski:1998rq,Becker:2007zj}.

\subsection{ S-matrix of  closed string tachyons}

The S-matrix element of \(n\) closed string tachyons is given by the following correlation function \cite{Polchinski:1998rq,Becker:2007zj}:
\beqa
A^{(n)}_{\rm sphere}&\sim&\int  d^2z_1\cdots d^2z_n <V_1(p_1)\cdots V_n(p_n)>\,,
\eeqa
where tachyon vertex operator is 
\beqa
V_j(k_j)=:e^{i p_j\cdot X(z_j)}::e^{i p_j\cdot \bar{X}(\bz_j)}:\,,\labell{ctvertex}
\eeqa
where \(p_j^2=4/\alpha'\). The world-sheet propagator of the holomorphic world-sheet fields \(X^{\mu}(z)\) is the same as \reef{pro}, and that of the antiholomorphic fields \(\bar{X}^{\mu}(\bar{z})\) is also similar to \reef{pro}. There is no correlation between holomorphic and antiholomorphic fields.

Using this propagator, one finds \cite{Polchinski:1998rq,Becker:2007zj}
\beqa
A^{(n)}_{\rm sphere}&\sim&\int  d^2z_1\cdots d^2z_n\prod_{0<i<j\leq n}|z_{ij}|^{\alpha'p_i\cdot p_j}\,,\labell{Ampc1}
\eeqa
where \(z_{ij}=z_i-z_j\). The integrand should be invariant under the following global \(SL(2,\mathbb{C})\) transformation:
\beqa
z&\rightarrow&\frac{az+b}{cz+d}\,,
\eeqa
where the constant parameters are complex and satisfy \(ad-bc=1\). Using the following on-shell relation
\beqa
\frac{\alpha'}{2}\sum_{j\neq i}^n p_i\cdot p_j&=&-2\,,\labell{on-shellc}
\eeqa
for \(i=1,2,\cdots,n\), one finds that the integrand in \reef{Ampc1} is invariant under the \(SL(2,\mathbb{C})\) transformation. To define the amplitude \reef{Ampc1} properly, one should remove this symmetry by fixing three vertex operators at arbitrary points in the complex plane.

If we define the old Mandelstam variables \(s_{ij}\) and the new Mandelstam variables \(s'_{ij}\) as
\beqa
s_{ij}=-\frac{\alpha'}{4} (p_i+p_j)^2&;&s'_{ij}=-\frac{\alpha'}{2} p_i\cdot p_j\,,\labell{oldnewc}
\eeqa
where the two indices of \(s_{ij}\) should not be the same as the two indices of \(s'_{ij}\). Then, in terms of these variables, the on-shell relation \reef{on-shellc} becomes
\beqa
s_{ij}+\sum_{l\neq i,j}^n s'_{il}&=&0\,,\labell{on-shellc1}
\eeqa
for \(i,j=1,2,\dots,n\). In the string-theory amplitude \reef{Ampc1}, for each particle label \(i\), one should write one of the factors \(\alpha' p_i\cdot p_j\) as \(\alpha' p_i\cdot p_j=-4-2s_{ij}\), and all others as \(\alpha' p_i\cdot p_j=-2s'_{ij}\).

The \(s\)-channel poles in the \(\alpha'\)-expansion are  massless poles, which should be reproduced by the corresponding field theory amplitude. The \(s'\)-channel poles would be tachyonic poles with twice the mass of the closed string tachyon in bosonic string theory. In fact, one can write \(s'_{ij}=-\alpha'(p_i+p_j)^2/4+2\), which corresponds to the propagation of a particle with twice the mass of the closed string tachyon. Hence, the \(\alpha'\)-expansion should not produce a pole in this channel. The poles present are exclusively massless poles. In other words, the \(\alpha'\)-expansion corresponds to a field theory that does not have couplings between three closed string tachyons. This is consistent with the observation that the covariant spacetime effective action in bosonic string theory cannot have an odd number of closed string tachyons \cite{Garousi:2026nvz}.

The amplitude \reef{Ampc1} can then be written in terms of the new and old Mandelstam variables as
\beqa
A^{(n)}_{\rm sphere}&\sim&\int d^2z_1\cdots d^2z_{n}\,\exp\Big[\sum_{0<i<j\leq n}\frac{\beta_i\beta_j}{|z_{ij}|^{4+2s_{ij}}}\Big]\prod'_{0<i<j\leq n}|z_{ij}|^{-2s'_{ij}}\,.\labell{Ampc2}
\eeqa
In the exponential term, it is again understood that one should expand it, pick out the terms multilinear in \(\beta_i\), and then set \(\beta_i\) to one. Using the on-shell relation \reef{on-shellc1}, one can easily verify that the above amplitude is invariant under the \(SL(2,\mathbb{C})\) transformation.

One should remove the \(SL(2,\mathbb{C})\) symmetry by fixing three vertex operators at arbitrary points in the complex plane. Fixing \(z_1=\bar{z}_1=0\), \(z_{n-1}=\bar{z}_{n-1}=1\), and \(z_n=\bar{z}_n=\infty\), the Faddeev–Popov determinant becomes \(J=z_n^2\bar{z}_n^2\), and the amplitude becomes well defined as
\beqa
A^{(n)}_{\rm sphere}&=&\alpha\int  d^2z_2\cdots d^2z_{n-2}\,\exp\Big[\sum_{0<i<j\leq n-1}\frac{\beta_i\beta_j}{|z_{ij}|^{4+2s_{ij}}}\Big]\prod'_{0<i<j\leq n-1}|z_{ij}|^{-2s'_{ij}}\,,\labell{Ampc21}
\eeqa
where \(|z_{1(n-1)}|=1\) and \(\alpha\) is a normalization constant that can be fixed by comparing with field theory. To perform the remaining integrals over the complex plane, it is convenient to use the KLT prescription \cite{Kawai:1985xq} to convert them to a multiple of two disk-level string amplitudes in appropriate orderings.

 \subsubsection{Four tachyon amplitude}

 For $n=4$, the amplitude \reef{Ampc21} is
\beqa
 A^{(4)}_{\rm sphere}&=&\alpha\int d^2z_2\Big[|z_{12}|^{-4-2s_{12}}|z_{23}|^{-2s'_{23}}+|z_{12}|^{-2s'_{12}}|z_{23}|^{-2s'_{23}}+|z_{12}|^{-2s'_{12}}|z_{23}|^{-4-2s_{23}}\Big]\nn\\
 &=&A^{(4)}_{\rm sphere}(s_{12},s'_{23})+A^{(4)}_{\rm sphere}(s'_{12},s'_{23})+A^{(4)}_{\rm sphere}(s'_{12},s_{23})\,.\labell{closed}
 \eeqa
 Using the KLT prescription \cite{Kawai:1985xq}, each of the closed string amplitudes can be written as
 \beqa
 A^{(4)}_{\rm sphere}(s_{12},s'_{23})&=& A^{(4)}_{\rm disk}(1234)(s_{12},s'_{23})\bar{A}^{(4)}_{\rm disk}(1324)(s_{12},s'_{23})\sin(\pi s'_{23})\,,\nn\\
  A^{(4)}_{\rm sphere}(s'_{12},s'_{23})&=& A^{(4)}_{\rm disk}(1234)(s'_{12},s'_{23})\bar{A}^{(4)}_{\rm disk}(1324)(s'_{12},s'_{23})\sin(\pi s'_{23})\,,\nn\\
   A^{(4)}_{\rm sphere}(s'_{12},s_{23})&=& A^{(4)}_{\rm disk}(1234)(s'_{12},s_{23})\bar{A}^{(4)}_{\rm disk}(1324)(s'_{12},s_{23})\sin(\pi s_{23})\,,
 \eeqa
 where
 \beqa
  A^{(4)}_{\rm disk}(1234)(s_{12},s'_{23})&=&\int_0^1dx_2\, x_2^{-2-s_{12}}(1-x_2)^{-s'_{23}}=\frac{\Gamma(-1-s_{12})\Gamma(1-s'_{23})}{\Gamma(-s_{12}-s'_{23})}\,,\nn\\
  \bar{A}^{(4)}_{\rm disk}(1324)(s_{12},s'_{23})&=&\int_0^1dx_3\, x_3^{-s'_{13}}(1-x_3)^{-s'_{23}}=\frac{\Gamma(1-s'_{13})\Gamma(1-s'_{23})}{\Gamma(2-s'_{13}-s'_{23})}\,.
 \eeqa
Similarly for the other amplitudes.

Using the relation \(\sin(\pi a)=\pi/[\Gamma(a)\Gamma(1-a)]\), one can write the closed string amplitude \reef{closed} as
 \beqa
  A^{(4)}_{\rm sphere}&=&\alpha\pi\Big[\frac{\Gamma(-1-s_{12})\Gamma(1-s'_{13})\Gamma(1-s'_{23})}{\Gamma(2+s_{12})\Gamma(s'_{13})\Gamma(s'_{23})}\nn\\&&+\frac{\Gamma(1-s'_{12})\Gamma(-1-s_{13})\Gamma(1-s'_{23})}{\Gamma(s'_{12})\Gamma(2+s_{13})\Gamma(s'_{23})}\nn\\&&+\frac{\Gamma(1-s'_{12})\Gamma(1-s'_{13})\Gamma(-1-s_{23})}{\Gamma(s'_{12})\Gamma(s'_{13})\Gamma(2+s_{23})}\Big]\,.\labell{Bosonic}
 \eeqa
The \(\alpha'\)-expansion of this amplitude has been studied in \cite{Garousi:2026imu,Garousi:2026sxb}. It has been shown that this expansion is consistent with the covariant effective action of bosonic string theory in the scheme in which the non-derivative tachyon appears only in the tachyon potential, and the tachyon potential has the following terms \cite{Garousi:2026imu}:
\beqa
V(T)=-\frac{1}{2!}T^2+\frac{1}{4!}T^4+\cdots,
\labell{VT11}
\eeqa
where the dots represent \(T^6\) and higher-order terms, which require analyzing the \(\alpha'\)-expansion of six-tachyon amplitudes and higher. 
In the next subsection we examine this amplitude.

  \subsubsection{Six tachyon amplitude}
  
   For $n=6$, the amplitude \reef{Ampc21} becomes
 \beqa
 A^{(6)}_{\rm sphere}&=&\alpha\int  d^2z_2d^2z_3d^2z_4\Big[|z_{12}|^{-4-2s_{12}}|z_{13}|^{-2s'_{13}}|z_{14}|^{-2s'_{14}}|z_{23}|^{-2s'_{23}}|z_{24}|^{-2s'_{24}}\nn\\&&\times|z_{25}|^{-2s'_{25}}|z_{34}|^{-4-2s_{34}}|z_{35}|^{-2s'_{35}}|z_{45}|^{-2s'_{45}}+\cdots\Big]=\sum_{n=1}^{15}A^{(6)}_n\,,\labell{A115}
 \eeqa
where \(s_{12}, s_{34}\) are old Mandelstam variables and all others are new Mandelstam variables. In the above equation, the dots represent 14 other terms in which the two old Mandelstam variables have different labels, i.e., \(s_{12}, s_{35}\) or \(s_{12}, s_{45}\), and so on. There are 15 Mandelstam variables. The 9 Mandelstam variables that appear in the above amplitude are independent. The other 6 variables can be written in terms of them. In the first term above, they are \(s_{12}, s'_{13}, s'_{14}, s'_{23}, s'_{24}, s'_{25}, s_{34}, s'_{35}, s'_{45}\). In the closed string amplitudes, these poles can all be physical poles.

Using the KLT relation \cite{Kawai:1985xq}, each amplitude can be written in terms of disk amplitudes. For example, \(A^{(6)}_1\) can be written as
\beqa
A^{(6)}_1&=&\alpha A^{(6)}_{\rm disk}(123456)\sin(\pi s_{12})\sin(\pi s'_{45})\Big[\bar{A}^{(6)}_{\rm disk}(231546)\sin(\pi s'_{13})\nn\\&&
+\bar{A}^{(6)}_{\rm disk}(321546)\sin(\pi (s'_{13}+s'_{23}))\Big]+{\rm permutation \,of }\, (234)\,.
\eeqa
Similar relations exist for \(A^{(6)}_2,\cdots,A^{(6)}_{15}\). The only difference is in their different old and new Mandelstam variables. In the open string amplitude, the first state is fixed at 0, the last one is fixed at infinity, and the one before the last is fixed at 1. The open string amplitude \(A^{(6)}_{\rm disk}(123456)\) corresponding to \(A^{(6)}_1\) is
\beqa
 A^{(6)}_{\rm disk}(123456)&=&\int _0^1 dx_2dx_3dx_4\Big[|x_{12}|^{-2-S_{12}}|x_{13}|^{-S'_{13}}|x_{14}|^{-S'_{14}}|x_{23}|^{-S'_{23}}|x_{24}|^{-S'_{24}}\nn\\&&\times|x_{25}|^{-S'_{25}}|x_{34}|^{-2-S_{34}}|x_{35}|^{-S'_{35}}|x_{45}|^{-S'_{45}}\Big]\,.
 \eeqa
The \(\alpha'\)-expansion of this amplitude has been studied in \cite{Oprisa:2005wu}. Using such an expansion, it would be interesting to find the \(\alpha'\)-expansion of the closed string amplitude \reef{A115}, from which the \(T^6\) couplings in the closed string tachyon potential \reef{VT11} can be found. We leave the details of this calculation for future work.

  \subsection{ S-matrix of  closed string massless  and tachyons}
  
The S-matrix element of \(m\) closed string gravitons and \(n\) closed string tachyons is given by the following correlation function \cite{Polchinski:1998rq,Becker:2007zj}:
\beqa
A^{(m+n)}_{\rm sphere}\sim\int  d^2z_1\cdots d^2z_{m+n} <V_1(\epsilon_{1},p_{1})\cdots V_m(\epsilon_{m},p_{m})V_{m+1}(p_{m+1})\cdots V_{m+n}(p_{m+n})>\,,\labell{Amnc}
\eeqa
where the tachyon vertex operator is given in \reef{ctvertex}, and writing the graviton polarization as \((\epsilon_a)_{\mu\nu}=(\zeta_a)_\mu(\bar{\zeta}_a)_\nu\), the vertex operator of the graviton can be written as
  \beqa
 V_a(p_a,\epsilon_a) &=&  \int d^2z_a \, :e^{ip_a\cdot X(z_a)+i\z_a\cdot \partial_{z_a} X(z_a)}:\,:e^{ip_a\cdot  X(\bar{z}_a)+i\bar{\z}_a\cdot \partial_{\bar{z}_a} X(\bar{z}_a)}:\,.\labell{cQgraviton}
 \eeqa
It is understood that one should expand the exponential term involving the polarization vectors and keep only the linear term in the polarization vectors.

Using the propagator \reef{pro} for the holomorphic fields \(X^\mu(z)\) and the corresponding propagator for the antiholomorphic fields \(\bar{X}^\mu(\bar{z})\), one finds \cite{Polchinski:1998rq,Becker:2007zj}
\beqa
A^{(m+n)}_{\rm sphere}&\!\!\!\!\!\sim\!\!\!\!\!&\int  d^2z_1\cdots d^2z_{m+n}\prod_{0<i<j\leq m+n}|z_{ij}|^{\alpha'p_i\cdot p_j}\exp\Big[\sum_{0<a<b\leq m}\frac{\z_a\cdot\z_b}{z_{ab}^2}-\sum_{i\neq a,m+n}\frac{p_i\cdot\z_a z_{(m+n)i}}{z_{ia}z_{(m+n)a}}\Big]\nn\\&&\times
\exp\Big[\sum_{0<a<b\leq m}\frac{\bar{\z}_a\cdot\bar{\z}_b}{\bz_{ab}^2}-\sum_{i\neq a,m+n}\frac{p_i\cdot\bar{\z}_a \bz_{(m+n)i}}{\bz_{ia}\bz_{(m+n)a}}\Big]\,,\labell{Amp10c}
\eeqa
where we have also used the on-shell relation \reef{rul}. It is also understood that one should expand the exponential term, keep only the linear order in each polarization vector, and then set \((\zeta_a)_\mu(\bar{\zeta}_a)_\nu=(\epsilon_a)_{\mu\nu}\). Using the following on-shell relations
\beqa
\frac{\alpha'}{2}\sum_{j\neq i}^{m+n}p_i\cdot p_j&=&-2\,,\nn\\
\frac{\alpha'}{2}\sum_{j\neq a}^{m+n}p_a\cdot p_j&=&0\,,\labell{on-shell4c}
\eeqa
where \(m<i\leq m+n\) and \(0<a\leq m\), one observes that the integrand in \reef{Amp10c} is invariant under the \(SL(2,\mathbb{C})\) transformation.

The second relation above dictates that the $\alpha'$-expansion of the amplitude should be an expansion around the new Mandelstam variables \(s'_{ai}\rightarrow 0\), where
\beqa
s'_{ai}&=&-\frac{\alpha'}{2} p_a\cdot p_i\,,\labell{S'aic}
\eeqa
where \(a\) is a label for the gravitons and \(i\) is a label for the tachyons or gravitons. Then the first relation in \reef{on-shell4c} indicates that, in order to be able to expand the amplitude at \(\alpha'\to 0\), one should change only one of the variables \(p_i\cdot p_j\) for each \(m<i\leq m+n\) to an old Mandelstam variable, and take all other variables as new Mandelstam variables. That is,
\beqa
s_{ij}=-\frac{\alpha'}{4}(p_i+p_j)^2\,,\,s'_{lk}=-\frac{\alpha' }{2}p_l\cdot p_k\,,\labell{sijc}
\eeqa
for \(m<i,j\leq m+n\), \(0<k,l\leq m\) and \(l\neq k\neq  j\). The on-shell relations then become
\beqa
s_{ij}+\sum_{l\neq i,j}^{m+n} s'_{il}&=&0\,,\nn\\
\sum_{l\neq a}^{m+n}s'_{al}&=&0\,,\labell{on-shell5c}
\eeqa
where \(0<a\leq m\) and \(m<i,j\leq m+n\). In the \(\alpha'\)-expansion, the \(s\)-channel and \(s'_{ab}\)-channel poles are massless poles, which should be present in the corresponding field theory. The \(s'_{ia}\)-channel poles for \(m<i\leq m+n\) are tachyonic poles, in which the mass squared of this tachyon is the same as the mass of the closed string tachyon in bosonic string theory. In fact, one can write \(s'_{ia}=-\alpha'(p_i+p_a)^2/4+1\), which corresponds to the propagation of the tachyon in this channel. However, the \(s'_{ij}\)-channel poles for \(m<i<j\leq m+n\) are tachyonic poles, in which the mass squared of this tachyon is twice the mass of the closed string tachyon in bosonic string theory. Hence, the \(\alpha'\)-expansion should not produce  pole in \(s'_{ij}\)-channel.

Writing the amplitude \reef{Amp10c} in terms of new and old Mandelstam variables \reef{sijc}, and fixing its \(SL(2,\mathbb{C})\) symmetry by fixing three vertex operators at \(z_1=\bar{z}_1=0\), \(z_{m+n-1}=\bar{z}_{m+n-1}=1\), and \(z_n=\bar{z}_n=\infty\), the Faddeev–Popov determinant becomes \(J=z_n^2\bar{z}_n^2\), and the amplitude becomes
\beqa
A^{(m+n)}_{\rm sphere}&\!\!\!\!\!=\!\!\!\!\!&\alpha\int  d^2z_2\cdots d^2z_{m+n-2}\,\exp\Big[\sum_{m<i<j\leq m+n-1}\frac{\beta_i\beta_j}{|z_{ij}|^{4+2s_{ij}}}\Big]\prod'_{0<i<j\leq n+m-1}|z_{ij}|^{-2s'_{ij}}\nn\\&&\times\exp\Big[\sum_{0<a<b\leq m}\frac{\z_a\cdot\z_b}{z_{ab}^2}-\sum_{i\neq a,m+n}\frac{p_i\cdot\z_a z_{(m+n)i}}{z_{ia}z_{(m+n)a}}\Big]\nn\\&&\times
\exp\Big[\sum_{0<a<b\leq m}\frac{\bar{\z}_a\cdot\bar{\z}_b}{\bz_{ab}^2}-\sum_{i\neq a,m+n}\frac{p_i\cdot\bar{\z}_a \bz_{(m+n)i}}{\bz_{ia}\bz_{(m+n)a}}\Big]\,,\labell{Amp10c2}
\eeqa
where \(|z_{1(m+n-1)}|=1\). To perform the remaining integrals over the complex plane, one should use the KLT prescription \cite{Kawai:1985xq} to convert them to a multiple of two disk-level string amplitudes in appropriate orderings.

 \subsubsection{Two graviton and two  tachyon amplitude}

For $m=2$ and $n=2$, the amplitude \reef{Amp10c2} is
\beqa
A^{(2+2)}_{\rm sphere}&\!\!\!\!\!=\!\!\!\!\!&\alpha\int  d^2z_2\,|z_{12}|^{-2s'_{12}}|z_{23}|^{-2s'_{23}}\labell{Amp10c21}\\&&\times\exp\Big[\sum_{0<a<b\leq 2}\frac{\z_a\cdot\z_b}{z_{ab}^2}-\sum_{i\neq a,4}\frac{p_i\cdot\z_a z_{4i}}{z_{ia}z_{4a}}\Big]
\exp\Big[\sum_{0<a<b\leq 2}\frac{\bar{\z}_a\cdot\bar{\z}_b}{\bz_{ab}^2}-\sum_{i\neq a,4}\frac{p_i\cdot\bar{\z}_a \bz_{4i}}{\bz_{ia}\bz_{4a}}\Big]\,.\nn
\eeqa
Note that since the particle labels 1, 2 correspond to massless states, in the \(\alpha'\)-expansion the \(s'_{12}\)-channel has a massless pole, and the \(s'_{23}\)-channel has a tachyon pole. Using the KLT prescription \cite{Kawai:1985xq}, the closed string amplitudes can be written as
 \beqa
 A^{(2+2)}_{\rm sphere}(s'_{12},s'_{23})&=& A^{(2+2)}_{\rm disk}(1234)(s'_{12},s'_{23})\bar{A}^{(2+2)}_{\rm disk}(1324)(s'_{12},s'_{23})\sin(\pi s'_{23})\,,
 \eeqa
 where
 \beqa
  A^{(2+2)}_{\rm disk}(1234)(s'_{12},s'_{23})&=&\int_0^1dx_2\, x_2^{-s'_{12}}(1-x_2)^{-s'_{23}}\exp\Big[\sum_{0<a<b\leq 2}\frac{\z_a\cdot\z_b}{z_{ab}^2}-\sum_{i\neq a,4}\frac{p_i\cdot\z_a z_{4i}}{z_{ia}z_{4a}}\Big]\,,\nn\\
  \bar{A}^{(2+2)}_{\rm disk}(1324)(s'_{12},s'_{23})&=&\int_0^1dx_3\, x_3^{-s'_{13}}(1-x_3)^{-s'_{23}}\exp\Big[\sum_{0<a<b\leq 2}\frac{\bar{\z}_a\cdot\bar{\z}_b}{\bz_{ab}^2}-\sum_{i\neq a,4}\frac{p_i\cdot\bar{\z}_a \bz_{4i}}{\bz_{ia}\bz_{4a}}\Big]\,.\nn
 \eeqa

For the simple case in which momenta do not contract with the polarization tensors, the above disk-level amplitudes become
\beqa
  A^{(2+2)}_{\rm disk}(1234)(s'_{12},s'_{23})&=&\z_1\cdot\z_2\int_0^1dx_2\, x_2^{-2-s'_{12}}(1-x_2)^{-s'_{23}}=\z_1\cdot\z_2\frac{\Gamma(-1-s'_{12})\Gamma(1-s'_{23})}{\Gamma(-s'_{12}-s'_{23})}\,,\nn\\
  \bar{A}^{(2+2)}_{\rm disk}(1324)(s'_{12},s'_{23})&=&\bar{\z}_1\cdot\bar{\z}_2\int_0^1dx_3\, x_3^{-s'_{13}}(1-x_3)^{-s'_{23}}=\bar{\z}_1\cdot\bar{\z}_2\frac{\Gamma(1-s'_{13})\Gamma(1-s'_{23})}{\Gamma(2-s'_{13}-s'_{23})}\,.\nn
 \eeqa
The sphere-level amplitude \reef{Amp10c21} for this simple case then becomes
\beqa
A^{(2+2)}_{\rm sphere}&\!\!\!\!\!=\!\!\!\!\!&\alpha\pi\Tr(\epsilon_1\cdot\epsilon_2^T)\frac{\Gamma(-1-s'_{12})\Gamma(1-s'_{23})\Gamma(1-s'_{13})}{\Gamma(2+s'_{12})\Gamma(s'_{13})\Gamma(s'_{23})}\,,
\eeqa
where we have used the on-shell relation \(s'_{12}+s'_{13}+s'_{23}=0\). The \(\alpha'\)-expansion of the above amplitude has been studied in \cite{Garousi:2026imu,Garousi:2026sxb}, and it has been shown that it is fully consistent with the effective action of bosonic string theory up to eight-derivative order that has been found by T-duality. One may compare the \(\alpha'\)-expansion of the sphere-level amplitude for the terms that involve contraction of momenta with the polarization tensor with the corresponding terms in the effective action found in \cite{Garousi:2026sxb}.

\subsection{ S-matrix in type 0 theory}

In type 0 theory, the correlation of the \(e^{p_i\cdot X}\) factor of the vertex operators again produces the factor \(|z_{ij}|^{\alpha' p_i\cdot p_j}\), as in the bosonic theory \reef{Amp10c}. In type 0 theory there are some contributions from the correlation of the world-sheet fields \(\psi^\mu\) and \(\phi\). The tachyon in type 0 satisfies the on-shell relation \(p_i^2=2/\alpha'\); hence, the on-shell condition \reef{on-shell4c} in the type 0 case is
\beqa
\frac{\alpha'}{2}\sum_{j\neq i}^{m+n}p_i\cdot p_j&=&-1\,,\nn\\
\frac{\alpha'}{2}\sum_{j\neq a}^{m+n}p_a\cdot p_j&=&0\,.\labell{on-shell4c0}
\eeqa
They guarantee that the amplitude is invariant under the \(SL(2,\mathbb{C})\) transformation. Then, defining the new and old Mandelstam variables as in \reef{S'aic} and \reef{sijc}, the factor \(|z_{ij}|^{\alpha' p_i\cdot p_j}\) in the amplitude can be extended as in \reef{Amp10c2}, with the difference that \(|z_{ij}|^{4+2s_{ij}}\) should be replaced by \(|z_{ij}|^{2+2s_{ij}}\). The amplitude of \(n\) tachyons becomes
\beqa
A^{(n)}_{\rm sphere}=\alpha\int  d^2z_2\cdots d^2z_{n-2}\,G_n\,\exp\Big[\sum_{0<i<j\leq n-1}\frac{\beta_i\beta_j}{|z_{ij}|^{2+2s_{ij}}}\Big]\prod'_{0<i<j\leq n-1}|z_{ij}|^{-2s'_{ij}}\,,
\eeqa
where \(G_n\) is the contribution from the correlation of the world-sheet fields \(\psi^\mu\) and \(\phi\). Note that, unlike in the amplitude \reef{Amp212}, there is no sign ambiguity in the exponential term in the above amplitude.

For four tachyons, similar to the open string case in Section 2.4, the correlation of the world-sheet fields \(\psi^\mu\) and \(\phi\) produces \(G=(p_1\cdot p_2)^2|z_{12}|^{-2}|z_{34}|^{-2}\). The amplitude is then
 \beqa
 A^{(4)}_{\rm sphere}&=&\alpha\int d^2 z_2\Big[(-1-s_{12})^2|z_{12}|^{-4-2s_{12}}|z_{23}|^{-2s'_{23}}\nn\\&&+(s'_{12})^2|z_{12}|^{-2-2s'_{12}}|z_{23}|^{-2s'_{23}}+(s'_{12})^2|z_{12}|^{-2-2s'_{12}}|z_{23}|^{-2-2s_{23}}\Big]\,.\nn
 \eeqa
Using the KLT relation \cite{Kawai:1985xq}, one finds
 \beqa
  A^{(4)}_{\rm sphere}&=&-\alpha\pi\Big[\frac{\Gamma(-s_{12})\Gamma(1-s'_{13})\Gamma(1-s'_{23})}{\Gamma(1+s_{12})\Gamma(s'_{13})\Gamma(s'_{23})}\nn\\&&+\frac{\Gamma(1-s'_{12})\Gamma(-s_{13})\Gamma(1-s'_{23})}{\Gamma(s'_{12})\Gamma(1+s_{13})\Gamma(s'_{23})}\nn\\&&+\frac{\Gamma(1-s'_{12})\Gamma(1-s'_{13})\Gamma(-s_{23})}{\Gamma(s'_{12})\Gamma(s'_{13})\Gamma(1+s_{23})}\Big]\,,\labell{type0}
 \eeqa
which has no tachyon pole, as expected in type 0 theory. Note that, in the corresponding bosonic string amplitude, there is a tachyon pole, which is expanded in the $\alpha'$-expansion. In contrast, no such tachyon pole appears in the type 0 theory. The $\alpha'$-expansion of the above amplitude gives rise to massless poles, which are reproduced by the leading-order effective action of type 0 theory, as well as contact terms that first appear at the eighth order in momenta, with coefficients proportional to $\zeta(3)$. These contact terms correspond to eight-derivative couplings involving four tachyons. Therefore, unlike in bosonic string theory, where the tachyon potential is generated by expanding the tachyon pole in the $\alpha'$-expansion, the absence of a tachyon pole in type 0 theory implies that there is no $T^4$ term or higher-order terms in the tachyon potential. We emphasize that the $\alpha'$-expansion employed here is precisely the one used in \cite{Garousi:2003db} to construct the effective action of type 0 theory.

\newpage

\section{Discussion}

In this paper, we have developed a systematic method for deriving the $\alpha'$-expansions of S-matrix elements involving tachyon and massless vertex operators. These S-matrix elements possess $SL(2,\mathbb{R})$ or $SL(2,\mathbb{C})$ invariance, which is associated with an on-shell identity following from momentum conservation. The right-hand side of this identity is independent of $\alpha'$, whereas the left-hand side is expressed as a sum of Mandelstam variables that depend linearly on $\alpha'$. Consequently, the identity, in its original form, is not directly compatible with an $\alpha'$-expansion. To resolve this issue, we use the mass-shell conditions of the external tachyons to introduce two sets of Mandelstam variables, which we refer to as the old and new Mandelstam variables. In terms of  these Mandelstam variables, the right-hand side of the on-shell identity vanishes, rendering the identity compatible with the $\alpha'$-expansion. Importantly, the S-matrix elements expressed in terms of these variables retain their $SL(2,\mathbb{R})$ or $SL(2,\mathbb{C})$ invariance. By fixing these symmetries through specifying the positions of three vertex operators at arbitrary points on the world-sheet, we obtain the corresponding amplitudes and their unambiguous $\alpha'$-expansions.

We have demonstrated that the resulting $\alpha'$-expansions are fully consistent with the ad hoc expansion prescriptions previously employed in the literature to determine covariant tachyon effective actions. Furthermore, our results provide additional support for the recent observation that consistency with string S-matrix elements requires the covariant spacetime effective action of bosonic string theory to exclude couplings involving an odd number of closed-string tachyons. Similarly, the covariant D-brane effective action in bosonic string theory should not contain couplings involving an odd number of open-string tachyons \cite{Garousi:2026nvz}.

Having established a systematic prescription for expanding tachyonic S-matrix elements, one can apply this method to higher-point amplitudes and use their $\alpha'$-expansions to determine the corresponding interactions in the effective field theory. For example, the disk-level S-matrix element involving three closed-string tachyon vertex operators in bosonic string theory or type 0 string theory can be used to determine the $T^3$ coupling in the tachyon function $f(T)$ introduced in \reef{f}. It would be interesting to investigate whether the resulting coupling agrees with the expansion of $1/\sqrt{1-T/2}$ which has been  proposed in \cite{Garousi:1999fu}. This function is also compatible with the geometrical interpretation of the tachyon in type 0 string theory as the radius associated with the two circles in the wedge space $S^1\vee S^1$ \cite{Baykara:2026gem}.

Another interesting direction is to derive the $\alpha'$-expansion of the six-open-string-tachyon S-matrix element. This would provide a means of determining the $\tau^6$ term in the open-string tachyon potential in both bosonic string theory \reef{v1} and type II superstring theory \reef{v2}. Similarly, the $\alpha'$-expansion of the six-closed-string-tachyon S-matrix element could be used to determine the $T^6$ term in the closed-string tachyon potential \reef{VT11} in bosonic string theory. These higher-point amplitudes would therefore provide further tests of the effective actions and could help determine their higher-order tachyon interactions.

It is straightforward to observe that the four-closed-string-tachyon amplitude in type 0 theory \reef{type0} is related to the corresponding amplitude in bosonic string theory \reef{Bosonic} as follows:
\beqa
A^{(4)\,\rm Bosonic}_{\rm sphere}(s_{12})&=&\frac{1}{(1+s_{12})^2}A^{(4)\,\rm Type 0}_{\rm sphere}(s_{12})\,,\nn\\
A^{(4)\,\rm Bosonic}_{\rm sphere}(s_{13})&=&\frac{1}{(1+s_{13})^2}A^{(4)\,\rm Type 0}_{\rm sphere}(s_{13})\,,\nn\\
A^{(4)\,\rm Bosonic}_{\rm sphere}(s_{23})&=&\frac{1}{(1+s_{23})^2}A^{(4)\,\rm Type 0}_{\rm sphere}(s_{23})\,,\labell{BosTypeI}
\eeqa
where $A^{(4)}(s_{12})$ denotes the part of the amplitude \reef{Bosonic} or \reef{type0} that contains a massless pole in the $s_{12}$-channel. Similar definitions apply to $A^{(4)}(s_{13})$ and $A^{(4)}(s_{23})$. Motivated by the KLT relations, which express closed-string amplitudes in terms of products of open-string amplitudes, we expect a similar relation to hold between the four-open-string-tachyon amplitude in bosonic string theory and the corresponding amplitude in type II superstring theory. In particular, we expect the following relations between the open-string amplitudes:
\beqa
A^{(4)\,\rm Bosonic}_{\rm disk}(S_{12})&=&\frac{1}{(1+S_{12})}A^{(4)\,\rm Type II}_{\rm disk}(S_{12})\,,\nn\\
A^{(4)\,\rm Bosonic}_{\rm disk}(S_{13})&=&\frac{1}{(1+S_{13})}A^{(4)\,\rm Type II}_{\rm disk}(S_{13})\,,\nn\\
A^{(4)\,\rm Bosonic}_{\rm disk}(S_{23})&=&\frac{1}{(1+S_{23})}A^{(4)\,\rm Type II}_{\rm disk}(S_{23})\,.\labell{BosTypeII}
\eeqa

The four-tachyon amplitudes presented in Sections 2.1.1 and 2.4.1 can be rewritten as follows:
\beqa
A^{(4)}_{\rm disk}&=&A^{(4)}_{\rm disk}(S_{12})+A^{(4)}_{\rm disk}(S_{13})+A^{(4)}_{\rm disk}(S_{23})
\eeqa
where the bosonic string amplitude in the $S_{12}$-channel is given by
\beqa
A^{(4)\,\rm Bosonic}_{\rm disk}(S_{12})=\alpha\Big[\frac{\Gamma(-1-S_{12})\Gamma(1-S'_{23})}{\Gamma(-S_{12}-S'_{23})}+\frac{\Gamma(-1-S_{12})\Gamma(1-S'_{13})}{\Gamma(-S_{12}-S'_{13})}+\frac{\Gamma(1-S'_{13})\Gamma(1-S'_{23})}{\Gamma(2-S'_{13}-S'_{23})}\Big]\,.\nn
\eeqa
The amplitudes in the $S_{13}$- and $S_{23}$-channels are obtained similarly. The amplitude in type II theory in the $S_{12}$-channel is given by
\beqa
A^{(4)\,\rm Type II}_{\rm disk}(S_{12})&=&-\alpha\Big[\frac{\Gamma(-S_{12})\Gamma(1-S'_{23})}{\Gamma(-S_{12}-S'_{23})}+\frac{\Gamma(-S_{12})\Gamma(1-S'_{13})}{\Gamma(-S_{12}-S'_{13})}-\frac{\Gamma(1-S'_{13})\Gamma(1-S'_{23})}{\Gamma(1-S'_{13}-S'_{23})}\Big]\,.\nn
\eeqa
The amplitudes in the $S_{13}$- and $S_{23}$-channels can be obtained similarly. Using the relation $x\Gamma(x)=\Gamma(1+x)$, one can readily verify that these amplitudes satisfy the relations in \reef{BosTypeII}. It would be interesting to investigate whether the relations \reef{BosTypeI} and \reef{BosTypeII} can be generalized to higher-point amplitudes.


\newpage

\begin{thebibliography}{9}

%\cite{Polchinski:1998rq}
\bibitem{Polchinski:1998rq}
J.~Polchinski,
%``String theory. Vol. 1: An introduction to the bosonic string,''
Cambridge University Press, 2007,
ISBN 978-0-511-25227-3, 978-0-521-67227-6, 978-0-521-63303-1
doi:10.1017/CBO9780511816079
%1010 citations counted in INSPIRE as of 13 Dec 2026

%\cite{Becker:2007zj}
\bibitem{Becker:2007zj} 
  K.~Becker, M.~Becker and J.~H.~Schwarz,
  ``String theory and M-theory: A modern introduction,''
  %%CITATION = INSPIRE-744404;%%
  %87 citations counted in INSPIRE as of 11 Jan 2017
  
  %\cite{Bergman:1999km}
\bibitem{Bergman:1999km}
O.~Bergman and M.~R.~Gaberdiel,
%``Dualities of type 0 strings,''
JHEP \textbf{07}, 022 (1999)
doi:10.1088/1126-6708/1999/07/022
[arXiv:hep-th/9906055 [hep-th]].
%135 citations counted in INSPIRE as of 13 Dec 2026
  
  %\cite{Klebanov:1998yya}
\bibitem{Klebanov:1998yya}
I.~R.~Klebanov and A.~A.~Tseytlin,
%``D-branes and dual gauge theories in type 0 strings,''
Nucl. Phys. B \textbf{546}, 155-181 (1999)
doi:10.1016/S0550-3213(99)00041-3
[arXiv:hep-th/9811035 [hep-th]].
%236 citations counted in INSPIRE as of 08 Aug 2026

%\cite{Dixon:1986iz}
\bibitem{Dixon:1986iz}
L.~J.~Dixon and J.~A.~Harvey,
%``String Theories in Ten-Dimensions Without Space-Time Supersymmetry,''
Nucl. Phys. B \textbf{274}, 93-105 (1986)
doi:10.1016/0550-3213(86)90619-X
%522 citations counted in INSPIRE as of 13 Dec 2026

%\cite{Alvarez-Gaume:1986ghj}
\bibitem{Alvarez-Gaume:1986ghj}
L.~Alvarez-Gaume, P.~H.~Ginsparg, G.~W.~Moore and C.~Vafa,
%``An O(16) x O(16) Heterotic String,''
Phys. Lett. B \textbf{171}, 155-162 (1986)
doi:10.1016/0370-2693(86)91524-8
%451 citations counted in INSPIRE as of 13 Dec 2026

%\cite{Font:2002pq}
\bibitem{Font:2002pq}
A.~Font and A.~Hernandez,
%``Nonsupersymmetric orbifolds,''
Nucl. Phys. B \textbf{634}, 51-70 (2002)
doi:10.1016/S0550-3213(02)00336-X
[arXiv:hep-th/0202057 [hep-th]].
%49 citations counted in INSPIRE as of 13 Dec 2026

%\cite{Sen:1999mh}
\bibitem{Sen:1999mh}
A.~Sen,
%``Descent relations among bosonic D-branes,''
Int. J. Mod. Phys. A \textbf{14}, 4061-4078 (1999)
doi:10.1142/S0217751X99001901
[arXiv:hep-th/9902105 [hep-th]].
%416 citations counted in INSPIRE as of 13 Dec 2026

%\cite{Sen:1999nx}
\bibitem{Sen:1999nx}
A.~Sen and B.~Zwiebach,
%``Tachyon condensation in string field theory,''
JHEP \textbf{03}, 002 (2000)
doi:10.1088/1126-6708/2000/03/002
[arXiv:hep-th/9912249 [hep-th]].
%443 citations counted in INSPIRE as of 13 Dec 2026

%\cite{Schnabl:2005gv}
\bibitem{Schnabl:2005gv}
M.~Schnabl,
%``Analytic solution for tachyon condensation in open string field theory,''
Adv. Theor. Math. Phys. \textbf{10}, no.4, 433-501 (2006)
doi:10.4310/ATMP.2006.v10.n4.a1
[arXiv:hep-th/0511286 [hep-th]].
%324 citations counted in INSPIRE as of 13 Dec 2026

%\cite{Berkovits:2000hf}
\bibitem{Berkovits:2000hf}
N.~Berkovits, A.~Sen and B.~Zwiebach,
%``Tachyon condensation in superstring field theory,''
Nucl. Phys. B \textbf{587}, 147-178 (2000)
doi:10.1016/S0550-3213(00)00501-0
[arXiv:hep-th/0002211 [hep-th]].
%257 citations counted in INSPIRE as of 13 Dec 2026

%\cite{Sen:1999md}
\bibitem{Sen:1999md}
A.~Sen,
%``Supersymmetric world volume action for nonBPS D-branes,''
JHEP \textbf{10}, 008 (1999)
doi:10.1088/1126-6708/1999/10/008
[arXiv:hep-th/9909062 [hep-th]].
%464 citations counted in INSPIRE as of 13 Dec 2026

%\cite{Garousi:2000tr}
\bibitem{Garousi:2000tr}
M.~R.~Garousi,
%``Tachyon couplings on nonBPS D-branes and Dirac-Born-Infeld action,''
Nucl. Phys. B \textbf{584}, 284-299 (2000)
doi:10.1016/S0550-3213(00)00361-8
[arXiv:hep-th/0003122 [hep-th]].
%395 citations counted in INSPIRE as of 13 Dec 2026

%\cite{Bergshoeff:2000dq}
\bibitem{Bergshoeff:2000dq}
E.~A.~Bergshoeff, M.~de Roo, T.~C.~de Wit, E.~Eyras and S.~Panda,
%``T duality and actions for nonBPS D-branes,''
JHEP \textbf{05}, 009 (2000)
doi:10.1088/1126-6708/2000/05/009
[arXiv:hep-th/0003221 [hep-th]].
%383 citations counted in INSPIRE as of 13 Dec 2026

%\cite{Kluson:2000iy}
\bibitem{Kluson:2000iy}
J.~Kluson,
%``Proposal for nonBPS D-brane action,''
Phys. Rev. D \textbf{62}, 126003 (2000)
doi:10.1103/PhysRevD.62.126003
[arXiv:hep-th/0004106 [hep-th]].
%276 citations counted in INSPIRE as of 13 Dec 2026



%\cite{Tseytlin:2000mt}
\bibitem{Tseytlin:2000mt}
A.~A.~Tseytlin,
%``Sigma model approach to string theory effective actions with tachyons,''
J. Math. Phys. \textbf{42}, 2854-2871 (2001)
doi:10.1063/1.1376129
[arXiv:hep-th/0011033 [hep-th]].
%144 citations counted in INSPIRE as of 13 Dec 2026

%\cite{Gerasimov:2000zp}
\bibitem{Gerasimov:2000zp}
A.~A.~Gerasimov and S.~L.~Shatashvili,
%``On exact tachyon potential in open string field theory,''
JHEP \textbf{10}, 034 (2000)
doi:10.1088/1126-6708/2000/10/034
[arXiv:hep-th/0009103 [hep-th]].
%360 citations counted in INSPIRE as of 13 Dec 2026

%\cite{Kutasov:2003er}
\bibitem{Kutasov:2003er}
D.~Kutasov and V.~Niarchos,
%``Tachyon effective actions in open string theory,''
Nucl. Phys. B \textbf{666}, 56-70 (2003)
doi:10.1016/S0550-3213(03)00498-X
[arXiv:hep-th/0304045 [hep-th]].
%194 citations counted in INSPIRE as of 13 Dec 2026

%\cite{Garousi:2007fn}
\bibitem{Garousi:2007fn}
M.~R.~Garousi,
%``On the effective action of D-brane-anti-D-brane system,''
JHEP \textbf{12}, 089 (2007)
doi:10.1088/1126-6708/2007/12/089
[arXiv:0710.5469 [hep-th]].
%21 citations counted in INSPIRE as of 13 Dec 2026

%\cite{Gross:1986iv}
\bibitem{Gross:1986iv}
D.~J.~Gross and E.~Witten,
%``Superstring Modifications of Einstein's Equations,''
Nucl. Phys. B \textbf{277}, 1 (1986)
doi:10.1016/0550-3213(86)90429-3
%1002 citations counted in INSPIRE as of 04 Nov 2024

%\cite{Gross:1986mw}
\bibitem{Gross:1986mw}
D.~J.~Gross and J.~H.~Sloan,
%``The Quartic Effective Action for the Heterotic String,''
Nucl. Phys. B \textbf{291}, 41-89 (1987)
doi:10.1016/0550-3213(87)90465-2
%1089 citations counted in INSPIRE as of 04 Nov 2024

%\cite{Veneziano:1968yb}
\bibitem{Veneziano:1968yb}
G.~Veneziano,
%``Construction of a crossing - symmetric, Regge behaved amplitude for linearly rising trajectories,''
Nuovo Cim. A \textbf{57}, 190-197 (1968)
doi:10.1007/BF02824451
%1753 citations counted in INSPIRE as of 13 Dec 2026

%\cite{Koba:1969kh}
\bibitem{Koba:1969kh}
Z.~Koba and H.~B.~Nielsen,
%``Manifestly crossing invariant parametrization of n meson amplitude,''
Nucl. Phys. B \textbf{12}, 517-536 (1969)
doi:10.1016/0550-3213(69)90071-6
%194 citations counted in INSPIRE as of 13 Dec 2026

%\cite{Virasoro:1969me}
\bibitem{Virasoro:1969me}
M.~A.~Virasoro,
%``Alternative constructions of crossing-symmetric amplitudes with regge behavior,''
Phys. Rev. \textbf{177}, 2309-2311 (1969)
doi:10.1103/PhysRev.177.2309
%338 citations counted in INSPIRE as of 13 Dec 2026

%\cite{Shapiro:1969km}
\bibitem{Shapiro:1969km} 
  J.~A.~Shapiro,
  %``Narrow-resonance model with regge behavior for pi pi scattering,''
  Phys.\ Rev.\  {\bf 179}, 1345 (1969).
  doi:10.1103/PhysRev.179.1345
  %%CITATION = doi:10.1103/PhysRev.179.1345;%%
  %200 citations counted in INSPIRE as of 14 Jan 2017

%\cite{Garousi:2026nvz}
\bibitem{Garousi:2026nvz}
M.~R.~Garousi,
``Tachyon couplings from S-matrix elements in bosonic string theory,''
[arXiv:2608.10667 [hep-th]].
%1 citations counted in INSPIRE as of 06 Sep 2026

%\cite{Tseytlin:1991bu}
\bibitem{Tseytlin:1991bu}
A.~A.~Tseytlin,
%``On the tachyonic terms in the string effective action,''
Phys. Lett. B \textbf{264}, 311-318 (1991)
doi:10.1016/0370-2693(91)90355-T
%51 citations counted in INSPIRE as of 07 Sep 2026

%\cite{Banks:1991sg}
\bibitem{Banks:1991sg}
T.~Banks,
%``The Tachyon potential in string theory,''
Nucl. Phys. B \textbf{361}, 166-172 (1991)
doi:10.1016/0550-3213(91)90620-D
%51 citations counted in INSPIRE as of 07 Sep 2026

%\cite{Tseytlin:1986zz}
\bibitem{Tseytlin:1986zz}
A.~A.~Tseytlin,
%``Ambiguity in the Effective Action in String Theories,''
Phys. Lett. B \textbf{176}, 92-98 (1986)
doi:10.1016/0370-2693(86)90930-5
%222 citations counted in INSPIRE as of 13 Dec 2026

%\cite{Garousi:2026imu}
\bibitem{Garousi:2026imu}
M.~R.~Garousi,
%``Tachyon-massless couplings at order {\ensuremath{\alpha}}$^{′}$ in bosonic string theory,''
JHEP \textbf{10}, 258 (2026)
doi:10.1007/JHEP10(2026)258
[arXiv:2609.07221 [hep-th]].
%1 citations counted in INSPIRE as of 13 Dec 2026

%\cite{Garousi:2026sxb}
\bibitem{Garousi:2026sxb}
M.~R.~Garousi,
``Tachyon and massless sectors of the bosonic string effective action,''
[arXiv:2610.38364 [hep-th]].
%0 citations counted in INSPIRE as of 13 Dec 2026


%\cite{Garousi:2002wq}
\bibitem{Garousi:2002wq}
M.~R.~Garousi,
%``On shell S matrix and tachyonic effective actions,''
Nucl. Phys. B \textbf{647}, 117-130 (2002)
doi:10.1016/S0550-3213(02)00903-3
[arXiv:hep-th/0209068 [hep-th]].
%81 citations counted in INSPIRE as of 09 Aug 2026

%\cite{Garousi:2003ur}
\bibitem{Garousi:2003ur}
M.~R.~Garousi,
%``S matrix elements and off-shell tachyon action with nonAbelian gauge symmetry,''
JHEP \textbf{12}, 036 (2003)
doi:10.1088/1126-6708/2003/12/036
[arXiv:hep-th/0307197 [hep-th]].
%24 citations counted in INSPIRE as of 09 Aug 2026

%\cite{Bitaghsir-Fadafan:2006iya}
\bibitem{Bitaghsir-Fadafan:2006iya}
K.~Bitaghsir-Fadafan and M.~R.~Garousi,
%``Non-Abelian expansion of S-matrix elements and non-Abelian tachyon DBI action,''
Nucl. Phys. B \textbf{760}, 197-220 (2007)
doi:10.1016/j.nuclphysb.2006.10.015
[arXiv:hep-th/0607249 [hep-th]].
%12 citations counted in INSPIRE as of 09 Aug 2026

%\cite{Garousi:2003pv}
\bibitem{Garousi:2003pv}
M.~R.~Garousi,
%``Off-shell extension of S matrix elements and tachyonic effective actions,''
JHEP \textbf{04}, 027 (2003)
doi:10.1088/1126-6708/2003/04/027
[arXiv:hep-th/0303239 [hep-th]].
%43 citations counted in INSPIRE as of 09 Aug 2026

%\cite{Garousi:2003db}
\bibitem{Garousi:2003db}
M.~R.~Garousi,
%``S matrix elements and closed string tachyon couplings in type 0 theory,''
Nucl. Phys. B \textbf{705}, 212-238 (2005)
doi:10.1016/j.nuclphysb.2004.10.055
[arXiv:hep-th/0309028 [hep-th]].
%5 citations counted in INSPIRE as of 09 Aug 2026

%\cite{Polchinski:1995mt}
\bibitem{Polchinski:1995mt}
J.~Polchinski,
%``Dirichlet Branes and Ramond-Ramond charges,''
Phys. Rev. Lett. \textbf{75}, 4724-4727 (1995)
doi:10.1103/PhysRevLett.75.4724
[arXiv:hep-th/9510017 [hep-th]].
%3167 citations counted in INSPIRE as of 14 Dec 2026

%\cite{Bachas:1995kx}
\bibitem{Bachas:1995kx}
C.~Bachas,
%``D-brane dynamics,''
Phys. Lett. B \textbf{374}, 37-42 (1996)
doi:10.1016/0370-2693(96)00238-9
[arXiv:hep-th/9511043 [hep-th]].
%421 citations counted in INSPIRE as of 14 Dec 2026

%\cite{Garousi:1996ad}
\bibitem{Garousi:1996ad}
M.~R.~Garousi and R.~C.~Myers,
%``Superstring scattering from D-branes,''
Nucl. Phys. B \textbf{475}, 193-224 (1996)
doi:10.1016/0550-3213(96)00316-1
[arXiv:hep-th/9603194 [hep-th]].
%252 citations counted in INSPIRE as of 14 Dec 2026

%\cite{Hashimoto:1996bf}
\bibitem{Hashimoto:1996bf}
A.~Hashimoto and I.~R.~Klebanov,
%``Scattering of strings from D-branes,''
Nucl. Phys. B Proc. Suppl. \textbf{55}, 118-133 (1997)
doi:10.1016/S0920-5632(97)00074-1
[arXiv:hep-th/9611214 [hep-th]].
%189 citations counted in INSPIRE as of 14 Dec 2026

%\cite{Garousi:1998fg}
\bibitem{Garousi:1998fg}
M.~R.~Garousi and R.~C.~Myers,
%``World volume interactions on D-branes,''
Nucl. Phys. B \textbf{542}, 73-88 (1999)
doi:10.1016/S0550-3213(98)00792-5
[arXiv:hep-th/9809100 [hep-th]].
%112 citations counted in INSPIRE as of 14 Dec 2026

%\cite{Garousi:1999fu}
\bibitem{Garousi:1999fu}
M.~R.~Garousi,
%``String scattering from D-branes in type 0 theories,''
Nucl. Phys. B \textbf{550}, 225-237 (1999)
doi:10.1016/S0550-3213(99)00152-2
[arXiv:hep-th/9901085 [hep-th]].
%45 citations counted in INSPIRE as of 14 Dec 2026

%\cite{Garousi:2003ai}
\bibitem{Garousi:2003ai}
M.~R.~Garousi,
%``Slowly varying tachyon and tachyon potential,''
JHEP \textbf{05}, 058 (2003)
doi:10.1088/1126-6708/2003/05/058
[arXiv:hep-th/0304145 [hep-th]].
%75 citations counted in INSPIRE as of 14 Dec 2026

%\cite{Stieberger:2009hq}
\bibitem{Stieberger:2009hq}
S.~Stieberger,
``Open {\&} Closed vs. Pure Open String Disk Amplitudes,''
[arXiv:0907.2211 [hep-th]].
%460 citations counted in INSPIRE as of 14 Dec 2026

  
  %\cite{Kawai:1985xq}
\bibitem{Kawai:1985xq} 
  H.~Kawai, D.~C.~Lewellen and S.~H.~H.~Tye,
  %``A Relation Between Tree Amplitudes of Closed and Open Strings,''
  Nucl.\ Phys.\ B {\bf 269}, 1 (1986).
  doi:10.1016/0550-3213(86)90362-7
  %%CITATION = doi:10.1016/0550-3213(86)90362-7;%%
  %553 citations counted in INSPIRE as of 14 Jan 2017
  
  %\cite{Oprisa:2005wu}
\bibitem{Oprisa:2005wu}
D.~Oprisa and S.~Stieberger,
``Six gluon open superstring disk amplitude, multiple hypergeometric series and Euler-Zagier sums,''
[arXiv:hep-th/0509042 [hep-th]].
%104 citations counted in INSPIRE as of 16 Dec 2026

%\cite{Baykara:2026gem}
\bibitem{Baykara:2026gem}
Z.~K.~Baykara, E.~Dudas and C.~Vafa,
``M-theory on $S^1\vee S^1$ as Type 0A,''
[arXiv:2603.13468 [hep-th]].
%12 citations counted in INSPIRE as of 08 Aug 2026












	
\end{thebibliography}
\end{document}